\documentclass[sigconf,nonacm,balance=false]{acmart}

\usepackage[english]{babel}
\usepackage{graphicx}
\usepackage{booktabs}
\usepackage{balance}
\usepackage{placeins}

\setcopyright{none}
\begin{document}

\title{MayDay: Designing a Workplace AI Companion for Interruption Management and Task Resumption}

\author{Pavankumar Chandankar}
\affiliation{
    \institution{University of Siegen}
    \city{Siegen}
    \country{Germany}
}

\author{Azarang Etemadi}
\affiliation{
    \institution{University of Siegen}
    \city{Siegen}
    \country{Germany}
}

\author{Gururaj Shetty}
\affiliation{
    \institution{University of Siegen}
    \city{Siegen}
    \country{Germany}
}

\renewcommand{\shortauthors}{Chandankar et al.}

\begin{abstract}

MayDay is a proposed AI-driven workplace companion designed to enhance productivity by supporting interruption management, reducing cognitive load, and promoting well-being in the workplace. Through routine task assistance, self-care recommendations, and personalized focus management, MayDay aims to support a healthier, more focused work environment.

The study follows a user-centered design approach, combining five semi-structured interviews with students working part-time, scenario-based design, affinity mapping, interactive wireframes, and a single enactment session. The findings highlight the need for user control over interruptions, break reminders, and data collection, as well as support for task resumption. The proposed AI functionality is explored through design prototypes and simulated interactions rather than a fully implemented autonomous system. The findings provide preliminary design insights rather than evidence of improvements in productivity or well-being.

\end{abstract}


\maketitle

\section{Introduction}
\label{sec:introduction}

In today's fast-paced work environment, constant interruptions, multitasking, and overwhelming task loads can disrupt ongoing work and increase stress \citep{Mark_2008,Czerwinski_2004}. With the rise of digital technologies and the pressure to remain connected, professionals find it challenging to maintain focus, manage interruptions, and resume work efficiently. To address these issues, we introduce MayDay, a workplace companion AI designed to help users manage interruptions, navigate complex workflows, reduce cognitive load, and promote a healthy balance between productivity and well-being.

Despite the availability of various productivity tools, many users find it difficult to manage their attention effectively, leading to decreased efficiency and heightened stress. Traditional methods of time management and focus enhancement often fail to address the personalized needs of users, motivating the exploration of more personalized and adaptive approaches.

Existing research on workplace interruptions has investigated both the consequences of interrupted work and the strategies employed by users to resume their tasks \citep{Mark_2008,Parnin_2011}. However, when an AI system is introduced to assist users in managing interruptions, the system itself can become an additional source of interruption. This raises questions regarding when the AI should intervene, what information should be presented to the user, and how much control the user should have over these interventions. These considerations are also relevant to the broader field of human-AI interaction, particularly in designing systems that respond appropriately to the context and preferences of users \citep{Amershi_2019}.

In this study, we explore the design of a workplace companion AI by considering three stages of interruption management: preventing interruptions, managing interruptions, and supporting task resumption. Rather than addressing these stages independently, we consider them within a common interaction design that also takes into account user autonomy, privacy, and individual working preferences.

\subsection{Research Questions}

In this study we aim to answer the following research questions:

\begin{enumerate}
    \item[\textbf{RQ1.}] How can AI assist in managing interruptions without overwhelming users with additional tasks?
    
    \item[\textbf{RQ2.}] What strategies can be implemented to help users resume work efficiently after interruptions?
    
    \item[\textbf{RQ3.}] How can AI systems improve focus span and promote well-being without adding to users' stress or workload?
\end{enumerate}

\subsection{Research Contributions}

The main contributions of this work are as follows:

\begin{itemize}
    \item A formative user study investigating the challenges, expectations, and preferences of users in relation to workplace interruptions, focus management, and AI-assisted productivity.

    \item A set of user-centered design requirements for workplace companion AI systems, derived from semi-structured interviews, scenario analysis, and iterative design.

    \item The design of MayDay, a workplace companion AI that brings together interruption management, task resumption, personalized focus management, and user control within a common interaction design.

    \item A preliminary enactment-based evaluation of the proposed design, providing qualitative insights into its perceived usefulness and potential limitations.
\end{itemize}

\section{Related Work}
\label{sec:related_work}

Research on managing interruptions and improving work resumption has identified significant challenges that affect productivity, task completion, and cognitive load in modern work environments.

\subsection{Workplace Interruptions and Task Switching}

\citet{Mark_2008} in their paper ``The Cost of Interrupted Work: More Speed and Stress'' studied how frequent interruptions impact task performance, stress, and productivity. Their findings showed that participants completed interrupted tasks in less time without a significant difference in work quality, but experienced increased stress, frustration, time pressure, and effort.

\citet{Czerwinski_2004} adopted a diary study approach in their work ``A Diary Study of Task Switching and Interruptions,'' capturing real-world data on how employees handled interruptions and task switching. They found that information workers frequently switched between tasks and experienced particular difficulties when returning to interrupted tasks.

Further investigating interruptions in computing environments, \citet{Iqbal_Horvitz_2007} conducted a field study examining how users suspend and recover ongoing tasks when interacting with computing systems.

While interruptions are often considered external events that disrupt ongoing activities, users may also initiate interruptions themselves by switching between tasks or engaging with unrelated applications. Therefore, supporting focus at workplaces requires consideration of both external interruptions and self-initiated distractions.

\subsection{Interruption Management and Context Awareness}

\citet{Iqbal_2005} examined how mental workload can serve as a predictor for determining the most suitable times to interrupt a person during a task. Building upon this research, \citet{Bailey_Iqbal_2008} investigated changes in mental workload during the execution of goal-directed tasks, particularly at boundaries between subtasks. Their findings provide a basis for identifying more appropriate moments to deliver notifications rather than interrupting users during cognitively demanding activities.

\citet{Mark_2017} investigated the impact of blocking distractions in the workplace to improve focus and productivity. Their findings highlight the importance of considering individual differences when designing systems for focus management, particularly as blocking distractions may also introduce additional stress for some users.

Similarly, \citet{Fitz_2019} investigated the effects of delivering smartphone notifications at predefined intervals instead of delivering them immediately. Their findings suggest that managing when notifications are delivered can be beneficial without necessarily eliminating access to information.

These studies suggest that preventing interruptions does not necessarily require blocking all incoming information. Instead, the timing, relevance, and priority of notifications need to be considered alongside the user's ongoing activities and preferences.

\subsection{Task Resumption and Cognitive Support}

Preventing interruptions is only one aspect of supporting users in maintaining focus. As interruptions cannot always be avoided, it is equally important to consider how users recover the context of their tasks and resume their activities.

\citet{Altmann_Trafton_2002} proposed an activation-based model of memory for goals, providing a theoretical foundation for understanding how previously suspended goals can be retrieved.

\citet{Parnin_2011} focused on how programmers manage interruptions in their study ``Resumption Strategies for Interrupted Programming Tasks.'' Their findings highlight the difficulties associated with restoring the context of unfinished programming tasks. In a related study, \citet{Parnin_DeLine_2010} investigated the effectiveness of automated cues in supporting the resumption of interrupted programming tasks.

These findings are particularly relevant to the design of MayDay, where task resumption is considered a distinct stage of interruption management. However, the narrow focus of these studies on programming tasks limits the direct applicability of their findings to other forms of cognitive work.

\subsection{Human-AI Interaction and User Autonomy}

The integration of AI into workplace tools introduces opportunities for automating routine activities, supporting decision-making, and providing personalized recommendations. However, the autonomous nature of these systems also raises questions concerning user control, intervention timing, and the appropriateness of automated actions.

\citet{Horvitz_1999} introduced principles for mixed-initiative user interfaces, emphasizing the integration of automated assistance with direct user control. Similarly, \citet{Amershi_2019} proposed guidelines for human-AI interaction, including the appropriate timing of services, efficient dismissal of unwanted assistance, support for correcting system behavior, and the provision of user controls.

\citet{Kuang_2024} investigated how the timing of automatically generated AI suggestions influences the experience of users performing usability evaluation. Their findings highlight the importance of considering user experience alongside task performance when designing proactive AI systems.

\citet{Tankelevitch_2024} examined the metacognitive demands associated with interacting with generative AI systems. Their work highlights that although AI can support users in completing tasks, interacting with these systems may introduce additional cognitive demands related to monitoring, evaluating, and regulating AI-generated outputs.

Research published subsequent to the original development of MayDay has further explored proactive AI assistance in programming environments \citep{Chen_2025} and the placement of user confirmation points during multi-step agentic AI tasks \citep{Zhou_2026}. These studies address related considerations concerning the timing of assistance and the balance between autonomous behavior and user involvement.

\subsection{Research Gap and Positioning of MayDay}

Existing research has examined interruption timing, notification management, task resumption, and proactive AI assistance from different perspectives. While these studies provide important foundations for designing intelligent systems, the present work explores how these mechanisms can be considered together within the interaction design of a workplace companion.

An additional consideration is the relationship between productivity and well-being. A system that encourages users to remain focused for extended periods may inadvertently discourage necessary breaks, while a system that frequently recommends breaks may itself become a source of distraction.

Rather than proposing a new computational model for detecting interruptions or estimating cognitive workload, this work investigates these considerations from a user-centered design perspective. The objective is to identify design requirements and interaction mechanisms that can inform the future development and evaluation of workplace companion AI systems.

\section{Research Methodology}
\label{sec:methodology}

The design and development of this project followed a user-centered design approach, starting with initial user research to identify common challenges associated with maintaining focus at work. Qualitative interviews were conducted with five students working part-time to understand their pain points and test the outlined scenarios. Moreover, competitive analysis, mood boards, design guidelines, wireframe designs, and user feedback shaped the development of the proposed AI system.

\subsection{Design Framework}
\label{sec:design_framework}

To structure our design process for effective problem-solving, we utilized the Double Diamond design approach developed by the Design Council \citep{DesignCouncil_DoubleDiamond}. This framework allowed us to explore and understand user needs and refine potential solutions through an iterative design process.

The four phases of the design process were as follows:

\begin{itemize}
    \item \textbf{Discover:} Literature review, competitive analysis, and semi-structured interviews to identify user pain points and expectations.

    \item \textbf{Define:} Affinity mapping and identification of the main challenges associated with maintaining focus, managing interruptions, and resuming work.

    \item \textbf{Develop:} Creation and iteration of context scenarios, user personas, storyboards, and interactive wireframes.

    \item \textbf{Deliver:} Preliminary enactment-based evaluation and identification of areas requiring further design refinement.
\end{itemize}

\begin{figure*}[t]
    \centering
    \includegraphics[width=\linewidth]{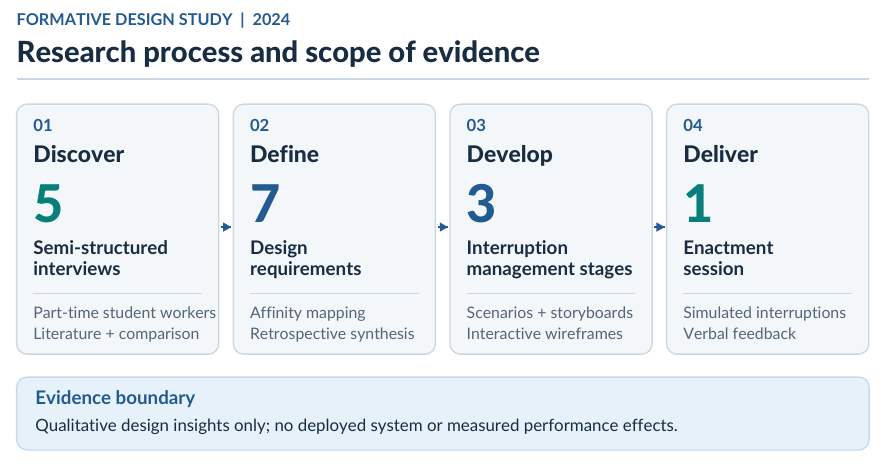}
    \caption{Research workflow following the Double Diamond design process, illustrating the formative study, retrospective synthesis of design requirements, prototyping, and preliminary enactment.}
    \label{fig:research_workflow}
\end{figure*}

Figure~\ref{fig:research_workflow} summarizes the research 
process, from formative user research to preliminary enactment.

A detailed description of the design process is provided in Appendix~\ref{app:detailed_methodology}.

\subsection{Formative User Research}
\label{sec:formative_methodology}

Five semi-structured interviews were conducted to investigate the challenges experienced by users when maintaining focus, managing interruptions, and resuming ongoing tasks.

Affinity mapping was employed to synthesize the gathered insights into categories such as pain points, goals, and expectations. The findings informed the development of user personas, scenario revisions, and the design of the proposed interaction mechanisms.

It is important to note that all the interviewees were students working part-time. Consequently, their experiences may not reflect the full range of challenges encountered across different professional environments.

\subsection{Scenario-Based Design and Prototyping}
\label{sec:scenario_methodology}

Scenario-based design was employed to explore how the proposed AI system could interact with users under different working conditions. The scenarios considered situations involving competing tasks, upcoming deadlines, external interruptions, self-initiated distractions, and difficulties in maintaining focus.

In addition to exploring potential benefits, the scenarios were used to identify situations in which the AI might provide inappropriate recommendations, interrupt users at unsuitable moments, or reduce their sense of control over ongoing activities.

The scenarios were subsequently refined based on feedback, and the resulting design considerations informed the development of interactive wireframes. Selected scenarios and design iterations are provided in Appendix~\ref{app:scenarios}.

\subsection{Enactment-Based Evaluation}
\label{sec:enactment_methodology}

To obtain actionable feedback from our users and ensure that our design solutions were aligned with their expectations, we opted for enactment testing rather than a traditional usability test.

Within HCI research, user enactments have been employed to investigate potential interactions with future technologies in situated contexts \citep{Odom_2012}.

In this study, a single enactment session was conducted using predefined workplace scenarios and simulated interruptions. The participant was asked to engage with the proposed interaction mechanisms and provide verbal feedback regarding their perceived usefulness and appropriateness.

The purpose of this evaluation was to obtain preliminary qualitative feedback and identify areas requiring further refinement, rather than to establish the effectiveness of the system through quantitative performance measurements.

The proposed functionalities represent design concepts explored through scenarios and wireframes rather than the capabilities of a fully implemented and deployed autonomous system.

\section{Formative User Study}
\label{sec:user_study}

To identify users' expectations and pain points, we conducted five semi-structured interviews with our target group. This approach allowed us to explore users' experiences in detail, uncovering specific needs related to focus management and productivity.

In the evaluation phase, for analyzing the gathered insights, we employed affinity mapping to synthesize key points into distinct categories such as pain points, goals, and expectations. An overview of the affinity mapping is provided in Appendix~\ref{app:user_research_materials}.

\subsection{Findings}
\label{sec:user_study_findings}

The following key user insights emerged from the semi-structured interviews, significantly shaping our understanding of user journeys and informing the development of user personas.

\subsubsection{Self-Regulated Breaks}
\label{sec:finding_breaks}

Users prefer to control their break times, indicating that taking breaks should be a personal choice based on self-control and task priorities. The option to turn off reminders for breaks is essential, as users find unsolicited notifications intrusive.

\subsubsection{Mental Health and Anxiety}
\label{sec:finding_anxiety}

Users expressed discomfort when the system indicates anxiety, particularly before high-stakes presentations. This feedback highlights the need for sensitivity in how AI interacts with users' emotional states.

\subsubsection{Data Privacy Concerns}
\label{sec:finding_privacy}

Interview feedback indicated a willingness to share progress and facial expression data under conditions of perceived anonymity. Users feel more comfortable with features like snoozing notifications or reminders if they can control them.

\subsubsection{Focus Challenges}
\label{sec:finding_focus}

Interview feedback concerning ADHD highlighted difficulties in maintaining focus, leading to frustration. Frequent interruptions from meetings exacerbate these challenges, highlighting the need for strategies that accommodate their work style. Users also expressed a desire for features that provide meditation sessions to improve focus.

\subsubsection{Email Management}
\label{sec:finding_email}

Setting specific times for checking emails is viewed unfavorably, as some users prefer the flexibility to prioritize urgent communications without being restricted by preset schedules.

\subsubsection{Motivational Features}
\label{sec:finding_motivation}

Users indicated that a rewards system could be a motivating factor in maintaining productivity, suggesting that gamification may enhance engagement. A simple reminder or snooze option for break notifications aligns with the user's preference for personal choice.

\subsubsection{Boredom and Focus Loss}
\label{sec:finding_boredom}

Users reported feelings of boredom at work, contributing to a loss of focus. This underlines the need for engaging content and activities to sustain attention. There is a demand for features that allow for the translation of meeting transcripts into local languages, enhancing accessibility and understanding.

\subsection{Implications for System Design}
\label{sec:user_study_implications}

The findings informed the creation of three user personas and the development of potential interaction mechanisms. The final user persona is presented in Appendix~\ref{app:user_research_materials}.

Across the findings, a recurring consideration is the importance of allowing users to determine how and when the AI intervenes in their ongoing activities. This consideration extends across break management, notification filtering, data collection, focus sessions, and motivational features.

Given the limited number of participants and their employment backgrounds, these findings are interpreted as exploratory design insights rather than requirements representative of the wider working population.

\section{Design Requirements}
\label{sec:design_requirements}

Based on the conducted literature review, formative user research, and iteration of scenarios, we identified a set of design requirements for workplace companion AI systems. These requirements address the challenges associated with maintaining focus, managing interruptions, and resuming work, while also considering user autonomy, privacy, and individual working preferences.

The following requirements represent a retrospective synthesis of the original user research and scenario-based design, considered alongside relevant findings from the literature.

\begin{description}

    \item[\textbf{DR1: Context-Aware Interruption Management.}]
    The AI system should consider the relevance, urgency, and timing of incoming information before interrupting the user. Notifications should be managed according to ongoing activities and upcoming commitments while preserving access to important communications \citep{Iqbal_2005,Bailey_Iqbal_2008}.

    \item[\textbf{DR2: Support for Task Resumption.}]
    The system should assist users in recovering the context of their work following interruptions. Relevant task information, incomplete activities, and contextual summaries should be made available to the user when returning to work \citep{Altmann_Trafton_2002,Parnin_2011,Parnin_DeLine_2010}.

    \item[\textbf{DR3: User Control Over AI Interventions.}]
    The AI system should provide users with control over the timing, frequency, and nature of its interventions. Users should be able to accept, dismiss, snooze, modify, or temporarily disable AI-generated recommendations \citep{Horvitz_1999,Amershi_2019}.

    \item[\textbf{DR4: Personalized Focus Management.}]
    The system should accommodate individual differences in working preferences, task demands, and challenges associated with maintaining focus. Personalization should support the user's preferred working style rather than impose additional constraints on how the user completes their tasks \citep{Mark_2017}.

    \item[\textbf{DR5: Privacy and Transparent Data Collection.}]
    The AI system should provide transparent information regarding the types of data it collects and the purposes for which these data are used. Users should retain control over monitoring features, subject to applicable legal requirements. Prohibited workplace emotion inference mechanisms should be excluded from future implementations.

    \item[\textbf{DR6: Support Without Additional Cognitive Load.}]
    The system should provide assistance in a manner that does not unnecessarily increase the user's cognitive load or workload. Recommendations should be prioritized and presented without requiring unnecessary interactions from the user \citep{Tankelevitch_2024}.

    \item[\textbf{DR7: Balancing Productivity and Well-being.}]
    The system should support users in managing their workload while respecting their preferences regarding breaks, personal habits, and well-being. Motivational features should recognize individual achievements without imposing additional performance pressure.

\end{description}

Table~\ref{tab:design_requirements} summarizes the relationship between the formative user research, the identified design requirements, and the proposed design features.

\begin{table*}[t]
    \centering
    \caption{Mapping of user research findings and design considerations to the proposed MayDay functionalities.}
    \label{tab:design_requirements}
    \small
    \begin{tabular}{@{}p{0.06\textwidth}
                        p{0.22\textwidth}
                        p{0.29\textwidth}
                        p{0.32\textwidth}@{}}
        \toprule
        \textbf{ID} &
        \textbf{Design Requirement} &
        \textbf{Motivating Findings and Considerations} &
        \textbf{Proposed Design Features} \\
        \midrule

        DR1 &
        Context-aware interruption management &
        Frequent interruptions, urgent communications, and unfavorable responses to predefined email schedules. &
        Notification prioritization, availability status, and context-aware notification delivery. \\

        \addlinespace

        DR2 &
        Support for task resumption &
        Challenges in recovering task context identified during scenario development and in existing literature. &
        Task summaries, contextual reminders, and incomplete task tracking. \\

        \addlinespace

        DR3 &
        User control over AI interventions &
        Preference for self-regulated breaks and control over AI-generated suggestions. &
        Accept, dismiss, and snooze options, configurable notifications, and temporary disabling of interventions. \\

        \addlinespace

        DR4 &
        Personalized focus management &
        Individual differences in working preferences, focus challenges, and responses to distraction management. &
        Customizable deep work sessions, editable timers, and distraction management. \\

        \addlinespace

        DR5 &
        Privacy and transparent data collection &
        Concerns regarding personal information, anonymity, and control over monitoring. &
        Configurable data-sharing preferences and user-controlled recording. \\

        \addlinespace

        DR6 &
        Support without additional cognitive load &
        Discomfort with intrusive recommendations and potential interaction demands identified in scenarios. &
        Concise task summaries, task decomposition, information prioritization, and reduced notification frequency. \\

        \addlinespace

        DR7 &
        Balancing productivity and well-being &
        Preference for flexible breaks, motivational features, and sensitivity regarding emotional states. &
        Optional break reminders, personalized habit support, progress tracking, and configurable rewards. \\

        \bottomrule
    \end{tabular}
\end{table*}

These requirements serve as a basis for the system design presented in the subsequent section. Although they are informed by the formative research and existing literature, their effectiveness and applicability across different workplace environments remain subject to further empirical investigation.

\section{MayDay: System Design}
\label{sec:system_design}

MayDay proposes a personalized approach to focus and productivity through AI-assisted interaction mechanisms that consider user privacy, autonomy, and individual working preferences.

The proposed interaction design is guided by the requirements identified in Section~\ref{sec:design_requirements}. The functionalities presented in this section describe the intended behavior of MayDay, explored through scenario-based design, storyboards, and interactive wireframes rather than a fully implemented autonomous AI system.

\subsection{Interruption Management Framework}
\label{sec:interruption_framework}

\begin{figure*}[t]
    \centering
    \includegraphics[width=\linewidth]{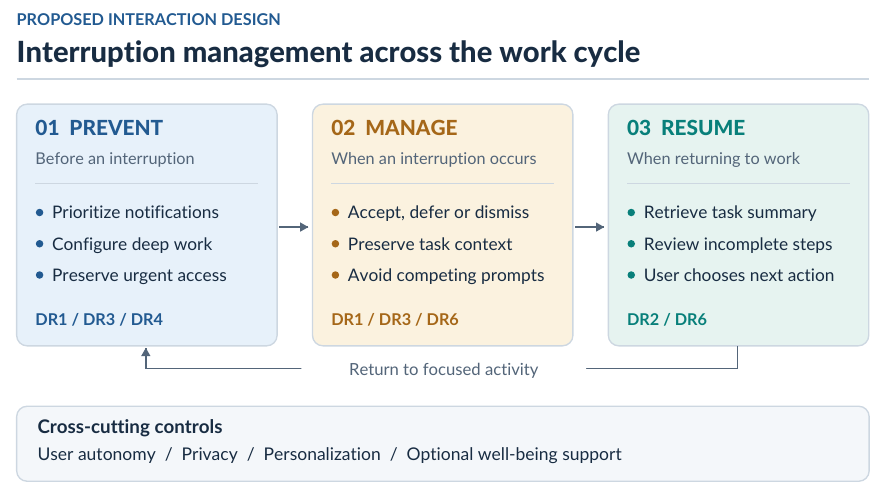}
    \caption{The three stages of MayDay's interruption management framework: interruption prevention, interruption management, and task resumption.}
    \label{fig:focus}
\end{figure*}

Based on the conducted literature review and formative user research, three main aspects of interruption management were considered in the design of MayDay: preventing interruptions, managing interruptions, and supporting task resumption, as illustrated in Figure~\ref{fig:focus}.

\subsubsection{Preventing Interruptions}

The first aspect focuses on reducing unnecessary interruptions before they occur. This includes managing incoming notifications, limiting exposure to digital distractions, and providing users with mechanisms for communicating their availability.

To help users stay focused, MayDay proposes a Deep Work Mode, which blocks selected distractions and allows users to determine when they wish to check emails or phones. Notifications of lower priority may be postponed, while important communications remain accessible.

This aspect primarily addresses DR1, DR3, and DR4.

\subsubsection{Managing Interruptions}

Not all interruptions can be prevented, particularly when they originate from colleagues, meetings, or urgent workplace responsibilities. Therefore, the second aspect focuses on supporting users when interruptions occur.

The proposed system should assist users in determining whether an interruption requires immediate attention or whether it can be postponed. This involves presenting relevant information in a concise manner and providing options to accept, dismiss, or defer the interruption.

When the interruption requires the user to suspend an ongoing task, the system should preserve relevant task information to support subsequent resumption.

This aspect primarily addresses DR1, DR3, and DR6.

\subsubsection{Supporting Task Resumption}

When an interruption happens, users may forget what they were doing or where they left off. This can be particularly challenging when the interrupted task involves multiple documents, applications, or intermediate steps.

The proposed system addresses this challenge through contextual reminders, task summaries, and information regarding incomplete activities. Upon returning to an interrupted task, the user should be able to access relevant information concerning their previous activities and the remaining steps.

Rather than automatically determining how the user should continue their work, the system should provide contextual information that allows the user to decide how to proceed.

This aspect primarily addresses DR2 and DR6.

\subsection{Task Management and Information Assistance}
\label{sec:task_management}

When users feel overwhelmed, MayDay can assist by automatically generating a comprehensive list of tasks. The AI categorizes related tasks and helps users prioritize based on deadlines and importance, providing a structured approach to managing their workload.

Within the proposed design, tasks are displayed according to their priority, with options to prioritize, snooze, or mark them as complete. For complex tasks, the system proposes a starting point by dividing the task into smaller steps.

MayDay also considers AI-assisted meeting transcription, task identification, email summarization, and the organization of follow-up activities.

In response to user concerns about autonomy and privacy, meeting recording is proposed as a user-initiated functionality. Recording should also be subject to the applicable permissions and consent requirements of other meeting participants.

AI-generated information should remain subject to user review. Actions such as sending emails, scheduling meetings, or modifying existing tasks should require appropriate user confirmation.

These functionalities address DR2, DR3, DR5, and DR6.

\subsection{Personalized Deep Work Mode}
\label{sec:deep_work}

Autonomy is prioritized here by allowing users to set the duration of Deep Work Mode, granting flexibility based on individual preferences. Additionally, users have the option to customize or disable this mode to maintain their personal work style.

The proposed Deep Work Mode includes customizable focus sessions, a visual timer, configurable notification preferences, optional background music, and access to relevant task information when resuming interrupted work.

During scenario development, we identified situations in which a predefined focus session might not align with the user's immediate responsibilities. For example, a focus session of 25 minutes may be inappropriate when the user has an upcoming meeting or requires additional preparation time.

Therefore, the proposed system should consider upcoming commitments when suggesting the duration of a focus session. However, the duration should remain manually editable by the user.

These design considerations address DR1, DR3, and DR4.

\subsection{Privacy and User Control}
\label{sec:privacy_interactions}

MayDay proposes text-based alerts and an individual chatbot interface to support discreet interactions within the immediate working environment.

The proposed settings allow users to control data collection and opt out of optional monitoring features.

Within the proposed interaction design, the settings menu provides mechanisms for customizing notifications, managing privacy settings, and adjusting personal preferences.

The original design also considered screen activity, facial tracking, and physiological information as potential sources of contextual information. These mechanisms are documented as part of the original design exploration rather than established system capabilities.

Future implementations should exclude prohibited workplace emotion inference mechanisms, as discussed in Section~\ref{sec:emotion_inference}.

These considerations primarily address DR3 and DR5.

\subsection{Well-being and Motivation}
\label{sec:wellbeing_features}

In addition to managing interruptions, MayDay considers the role of personalized break reminders, self-care activities, and social interactions in supporting users throughout their workday.

The formative user study highlighted that users prefer to control their break times and may perceive unsolicited reminders as intrusive. Consequently, the proposed system should provide users with the flexibility to accept, postpone, or dismiss well-being recommendations.

MayDay incorporates a proposed reward system that recognizes and celebrates user achievements, such as maintaining focus or completing tasks.

The reward system can be tailored to each user, ensuring that the focus is on individual progress and personal productivity standards, rather than a one-size-fits-all approach.

\begin{figure*}[t]
    \centering
    \includegraphics[width=\linewidth]{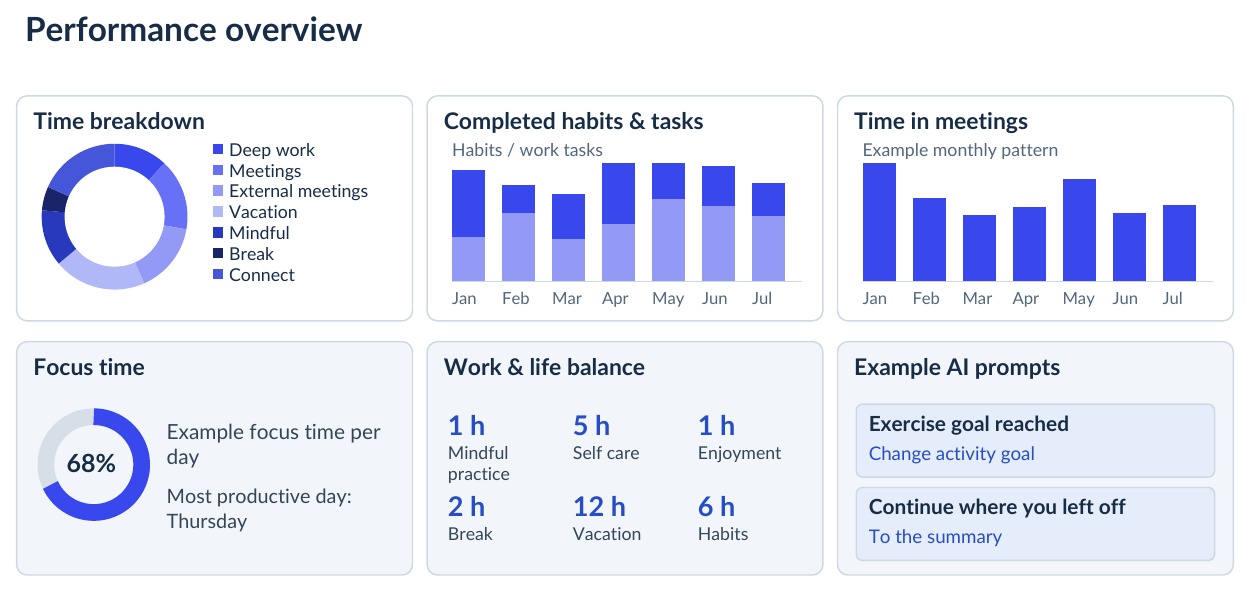}
    \caption{MayDay's performance overview interface illustrating time allocation, task completion, focus duration, work--life balance, and personalized AI assistance using example data.}
    \label{fig:Overview}
\end{figure*}

Figure~\ref{fig:Overview} illustrates the proposed performance overview, which provides users with information regarding their focus sessions, completed activities, and individual progress.

Reward mechanisms should remain optional, and the collected information should not be interpreted as a direct measurement of productivity, cognitive performance, or well-being.

These functionalities address DR3, DR4, and DR7.

\subsection{Scenario-Based Design and Interactive Wireframes}
\label{sec:interactive_wireframes}

The design process for MayDay was iterative, starting with wireframes based on the defined scenarios, user research findings and competitive analysis.

The design of MayDay is complemented by interactive wireframes that serve as a visual blueprint for the user interface (UI) and user experience (UX). These wireframes illustrate the layout, functionality, and interaction flow of the application.

The proposed interface consists of a home screen, email assistance, task management, focus mode activation, progress tracking, and configurable privacy and notification settings.

An important aspect of scenario development was the identification of potential errors in the proposed AI behavior. These included inappropriate intervention timing, excessive recommendations, insufficient personalization, and reduced user control.

The detailed scenarios and their iterations are provided in Appendix~\ref{app:scenarios}. Additional interface and visual design materials are provided in Appendix~\ref{app:visual_design}.

Due to the limited number of interactive wireframes developed during the original project, a comprehensive usability evaluation of all proposed features was not conducted. Instead, the design was explored through a preliminary enactment session.

\section{Preliminary Evaluation}
\label{sec:evaluation}

\subsection{Evaluation Procedure}
\label{sec:evaluation_procedure}

To obtain actionable feedback from our users and ensure that our design solutions were aligned with their expectations, we opted for enactment testing rather than a traditional usability test. This decision was influenced by the fact that an insufficient number of interactive wireframes had been developed, requiring further iteration.

We set up a single enactment session, due to time limitations, that placed the participant in a workplace scenario where interruptions were simulated using predefined scripts. The participant was asked to resume tasks after interruptions, use the AI's features for managing breaks, notifications, and task resumption, and provide verbal feedback throughout the session. We observed the participant's actions, noting their ease of use, decision-making process, and responses to interruptions and AI interventions.

The evaluation was exploratory in nature and relied on observations and verbal feedback. The objective was to investigate the perceived usefulness and appropriateness of the proposed interaction mechanisms rather than establish their effectiveness through quantitative performance measurements.

\subsection{Qualitative Findings}
\label{sec:evaluation_findings}

\subsubsection{Interruption Management and User Control}

During the enactment test, the participant responded positively to MayDay's interruption management features. He found the performance overview, task summaries and personalized well-being suggestions particularly useful but expressed a desire for more control over when the AI provided these recommendations.

Based on this feedback, future iterations should adjust the timing and frequency of notifications to give users more autonomy over their workflow.

\subsubsection{Task Resumption}

Furthermore, the participant appreciated the ease of resuming work after interruptions, facilitated by the simulated presentation of automated task summaries that allowed him to quickly pick up where he left off.

This feedback suggests that providing relevant contextual information may be useful when users return to interrupted activities. Nevertheless, the evaluation did not measure resumption latency or compare the proposed approach with alternative resumption strategies.

\subsubsection{Well-being and Progress Tracking}

The participant found the personalized break reminders, self-care suggestions, and prompts to connect with colleagues particularly helpful.

The participant also responded positively to the proposed performance overview, which presents information concerning ongoing activities, focus sessions, and individual progress.

The proposed interface for supporting personal habits and well-being activities is provided in Appendix~\ref{app:visual_design}.

\subsection{Implications for Design}
\label{sec:evaluation_implications}

Table~\ref{tab:evaluation_findings} summarizes the reported observations and their relationship to the proposed design requirements.

\begin{table*}[t]
    \centering
    \caption{Qualitative observations from the preliminary enactment session and corresponding design implications.}
    \label{tab:evaluation_findings}
    \small
    \begin{tabular}{@{}p{0.20\textwidth}
                        p{0.31\textwidth}
                        p{0.30\textwidth}
                        p{0.10\textwidth}@{}}
        \toprule
        \textbf{Design Feature} &
        \textbf{Reported Feedback} &
        \textbf{Design Implication} &
        \textbf{Related DRs} \\
        \midrule

        Interruption management &
        Positive response to the proposed interruption management features. &
        Further investigate the appropriateness and timing of interventions. &
        DR1, DR3 \\

        \addlinespace

        Task resumption &
        Appreciation of task summaries when returning to interrupted activities. &
        Preserve relevant task context and provide accessible resumption cues. &
        DR2, DR6 \\

        \addlinespace

        AI-generated recommendations &
        Preference for greater control over when recommendations are provided. &
        Allow users to configure, postpone, or dismiss interventions. &
        DR3, DR4 \\

        \addlinespace

        Well-being features &
        Positive feedback regarding break reminders, self-care suggestions, and social connection prompts. &
        Retain optional features while respecting individual preferences. &
        DR3, DR7 \\

        \addlinespace

        Performance overview &
        Positive response to the presentation of individual progress. &
        Further investigate the relevance and presentation of progress-related information. &
        DR4, DR6, DR7 \\

        \bottomrule
    \end{tabular}
\end{table*}

An important consideration emerging from the evaluation is that the usefulness of an AI-generated recommendation does not necessarily imply that the user wishes to receive it at the moment it is presented.

As a result of the time constraints during the original project, we were only able to conduct one enactment session, which we acknowledge as a significant limitation in our findings.

The observations provide preliminary design insights rather than evidence that the proposed functionalities improve productivity, reduce cognitive load, or promote well-being.

\section{Discussion}
\label{sec:discussion}

Through formative user research, scenario-based design, and preliminary enactment, we explored how an AI-driven workplace companion could support users in managing interruptions, maintaining focus, and resuming work while considering their working preferences, autonomy, and well-being.

An important consideration emerging from the study is that the introduction of AI into workplace environments does not necessarily eliminate the challenges associated with interruptions. While an AI system can provide assistance in organizing tasks, managing notifications, and recovering task context, its own recommendations may introduce additional interruptions and cognitive demands.

\subsection{Managing Interruptions Without Additional Workload}
\label{sec:discussion_rq1}

Regarding RQ1, the findings suggest that interruption management should not be limited to reducing the number of notifications. The relevance of incoming information, the timing of its presentation, and the user's current responsibilities also need to be considered.

Existing research on mental workload, interruption timing, and notification batching provides a foundation for identifying appropriate moments to deliver information \citep{Iqbal_2005,Bailey_Iqbal_2008,Fitz_2019}.

Unlike applications that primarily present incoming information, a proactive AI system may independently generate suggestions based on its interpretation of the user's activities. Consequently, the system needs to consider not only which external interruptions should be managed but also whether its own assistance should be presented at a particular moment.

From a design perspective, remaining inactive should be considered a valid system behavior. The absence of an intervention does not necessarily indicate that the system has failed to provide assistance. In certain situations, avoiding an unnecessary interruption may be more supportive than presenting a potentially useful recommendation.

For workplace companion AI, the interaction cost introduced by the system should therefore be considered alongside the assistance it provides \citep{Tankelevitch_2024}.

\subsection{Supporting the Recovery of Task Context}
\label{sec:discussion_rq2}

Regarding RQ2, preserving relevant task information and presenting accessible resumption cues represent potential strategies for supporting users following interruptions. These considerations are consistent with existing research on memory for goals and contextual resumption cues \citep{Altmann_Trafton_2002,Czerwinski_2004,Iqbal_Horvitz_2007,Parnin_2011,Parnin_DeLine_2010}.

During the preliminary enactment session, the participant appreciated the proposed task summaries when returning to interrupted activities.

An additional consideration concerns the amount of information presented during task resumption. A detailed summary may provide useful context but may also require considerable effort to review. Conversely, an excessively simplified summary may omit information that is necessary for recovering the user's previous intentions.

Furthermore, inaccurate AI-generated summaries may introduce confusion rather than facilitate resumption. Contextual summaries should therefore remain accessible for user review and correction.

Further investigation is required to determine which contextual information is most useful and whether its presentation results in measurable improvements in task resumption.

\subsection{Balancing Focus, Productivity, and Well-being}
\label{sec:discussion_rq3}

Regarding RQ3, the findings highlight a potential conflict between the intended objectives of a workplace companion AI. While encouraging users to remain focused may support the completion of ongoing tasks, extended periods of focused work without sufficient breaks may not align with the user's well-being preferences.

Similarly, frequently encouraging users to take breaks may interfere with their ability to complete demanding activities.

Research on blocking workplace distractions has identified differences in how users respond to distraction management mechanisms \citep{Mark_2017}. This suggests that a uniform approach to maintaining focus may not accommodate the different working preferences and circumstances of users.

Within MayDay, customizable focus sessions, optional break reminders, progress tracking, and motivational features were considered as potential mechanisms for supporting individual working preferences.

However, the purpose of progress tracking should be to support personal awareness rather than encourage users to continuously increase their measured productivity. The present study does not establish whether these mechanisms improve focus span, reduce stress, or promote physical and mental well-being.

\subsection{Autonomous Assistance and User Autonomy}
\label{sec:autonomous_assistance}

The design of MayDay introduces a distinction between the autonomy of the AI system and the autonomy of the user.

An autonomous AI system may independently identify potential opportunities to provide assistance. However, increasing the degree of system autonomy does not necessarily imply that the user should have less control over the interaction.

These two forms of autonomy can coexist when the system provides assistance without requiring the user to follow its recommendations.

Nevertheless, different types of assistance require different levels of user involvement. Presenting a task summary, for example, has different consequences from recording a meeting, sending an email, or modifying a user's schedule.

The degree of autonomy provided to the system should therefore consider the potential consequences of its actions. This consideration is consistent with existing research on mixed-initiative interaction, proactive AI assistance, and confirmation mechanisms in agentic AI systems \citep{Horvitz_1999,Amershi_2019,Kuang_2024,Chen_2025,Zhou_2026}.

\subsection{Personalization and Contextual Uncertainty}
\label{sec:personalization_uncertainty}

Information regarding ongoing activities, upcoming deadlines, application usage, and previously expressed preferences may provide useful contextual information, but it does not necessarily provide a complete understanding of the user's intentions.

For example, frequent switching between applications may indicate difficulty maintaining focus. However, it may also be a necessary part of completing a task that requires information from multiple sources.

Similarly, the dismissal of a break reminder does not necessarily indicate that the user considers break reminders generally unhelpful. It may instead indicate that the reminder was presented at an inappropriate moment.

Consequently, personalization should not rely exclusively on interpreting individual behavioral observations. The system should provide users with mechanisms for communicating their preferences and correcting inappropriate interpretations.

These considerations extend beyond MayDay and may inform the design of other proactive workplace AI systems. However, their applicability remains subject to further empirical investigation.

\section{Ethical and Privacy Considerations}
\label{sec:ethical_considerations}

The integration of AI into workplace environments introduces several ethical considerations, particularly when the system interacts with personal information, monitors user activities, or provides recommendations based on its interpretation of user behavior.

\subsection{Data Privacy and Workplace Monitoring}
\label{sec:data_privacy}

Providing personalized assistance may involve accessing information concerning ongoing activities, workplace communications, application usage, and individual working preferences.

The proposed system should therefore consider data minimization, collecting only the information necessary to provide the requested functionality. Users should be informed about which information is collected, how it is processed, and whether it is retained or transferred to external services.

Within the European Union, these considerations are relevant to the General Data Protection Regulation (GDPR), particularly its requirements concerning purpose limitation, data minimization, storage limitation, and data protection by design and by default \citep{EU_GDPR_2016}.

Obtaining valid consent within workplace environments requires additional consideration due to the potential imbalance of power between employees and employers \citep{EDPB_Consent_2020}.

MayDay is intended to support the individual user rather than provide a mechanism for monitoring or ranking employees. Individual activity records and progress information should not be made available to employers or other unauthorized parties by default.

\subsection{Emotion Inference and Physiological Monitoring}
\label{sec:emotion_inference}

The original design explored the potential use of facial tracking, eye tracking, and physiological information to identify situations in which users might benefit from additional assistance.

However, interpreting emotional or cognitive states from observable behavior introduces considerable uncertainty. Existing research highlights the limitations associated with inferring emotions from facial movements across individuals, situations, and cultural contexts \citep{Barrett_2019}.

Article 5(1)(f) of the European Union Artificial Intelligence Act prohibits AI-based workplace emotion inference within the scope of the regulation, subject to exceptions for medical or safety purposes \citep{EU_AI_Act_2024}. The relevant prohibition became applicable on 2 February 2025, subsequent to the original development of MayDay.

Consequently, the emotion inference mechanisms explored in the original scenarios and wireframes should be understood as historical design concepts rather than functionalities proposed for workplace deployment under the current European regulatory framework.

Future implementations should instead prioritize explicit user preferences, self-reported information, and task-related contextual information that does not require the inference of emotional states from biometric data.

\subsection{Responsible AI Interventions}
\label{sec:responsible_interventions}

The system should distinguish between providing information, suggesting actions, and executing actions on behalf of the user.

Actions involving sensitive information, external communication, or changes to existing workplace responsibilities should require appropriate authorization and confirmation. Meeting recording should also account for the applicable permissions and consent requirements of other participants.

Furthermore, the proposed system should avoid interpreting differences in working patterns, focus duration, or break frequency as indicators of insufficient productivity or engagement.

The proposed well-being features are intended to support everyday working habits rather than diagnose medical conditions, determine an individual's mental health status, or provide personalized treatment recommendations.

\subsection{Research Ethics and Participant Privacy}
\label{sec:research_ethics}

The original research was conducted in 2024 as part of the Making Automated Systems course at the University of Siegen. The study involved five semi-structured interviews and one preliminary enactment session.

The original project report does not provide sufficient documentation regarding the participant consent procedure, formal ethical review, or data retention arrangements. Accordingly, no claim of formal ethics committee approval is made in this manuscript.

Further research involving participants should establish appropriate ethical review and consent procedures in accordance with applicable institutional requirements and established ethical expectations for computing research involving human participants \citep{ACM_HumanParticipants_2021}.

The ethical considerations presented in this section represent proposed safeguards rather than properties verified through the present study.

\section{Limitations and Future Work}
\label{sec:limitations_future_work}

\subsection{Participant Sample and Research Methodology}
\label{sec:limitation_sample}

The formative user study involved five participants, which limits the diversity of experiences, working preferences, and workplace conditions considered during the design process. Furthermore, all interviewees were students working part-time. Consequently, their experiences may not reflect the full range of challenges encountered across different professional environments.

The original project report also provides limited documentation regarding participant recruitment, interview duration, the detailed interview procedure, and the process through which the identified themes were refined.

The design requirements presented in Section~\ref{sec:design_requirements} represent a retrospective synthesis of the original user research, scenario development, and relevant literature. They were not independently validated as a complete set of requirements during the original study.

\subsection{Prototype Fidelity and Evaluation}
\label{sec:limitation_prototype}

The design of MayDay was explored through scenarios, storyboards, and interactive wireframes. Although these materials provided a basis for investigating potential interactions, they did not constitute a fully implemented autonomous AI system.

As a result of the time constraints during the original project, we were only able to conduct one enactment session, which we acknowledge as a significant limitation in our findings.

No quantitative measurements of task completion time, resumption latency, interruption frequency, cognitive workload, or perceived stress were reported. The study also did not include a comparison with existing productivity tools, alternative interaction designs, or a condition in which users performed their activities without AI assistance.

Furthermore, the preliminary evaluation did not investigate how users interact with the proposed system over extended periods.

Consequently, the present findings should not be interpreted as evidence that the proposed MayDay design is more effective than existing approaches to interruption management.

\subsection{Future System Development and Evaluation}
\label{sec:future_development}

Future development should prioritize the three main aspects of interruption management identified during the original design process: preventing interruptions, managing interruptions, and supporting task resumption.

An important consideration is to achieve useful personalization without requiring extensive or intrusive monitoring. Future implementations should therefore investigate the extent to which relevant assistance can be provided using limited task-related information and user-defined preferences.

Moving forward, the next step of this project will be to develop more responsive components and interactive prototypes to conduct usability testing with a diverse group of users and refine the design based on the feedback from these testing sessions.

Following functional implementation, controlled comparative studies should investigate interruption frequency, resumption latency, task performance, cognitive workload, perceived control, and the appropriateness of AI-generated interventions.

Longitudinal evaluations would provide an opportunity to investigate changes in user preferences, perceived usefulness, intervention fatigue, and the continued use of the proposed interaction mechanisms.

A detailed roadmap for future system development and evaluation is provided in Appendix~\ref{app:future_development}.

A combination of quantitative measurements and qualitative feedback would provide a more comprehensive understanding of how the proposed interaction mechanisms influence users' activities and experiences.

\section{Conclusion}
\label{sec:conclusion}

In this study, we explored the design of MayDay, an AI-driven workplace companion integrating interruption prevention, interruption management, task resumption, personalized productivity features, and well-being support.

Through five semi-structured interviews, scenario-based design, affinity mapping, interactive wireframes, and a preliminary enactment session, we investigated user challenges and preferences regarding AI-assisted productivity. The findings informed seven design requirements addressing interruption management, task resumption, user control, personalization, privacy, cognitive load, and well-being.

An important consideration emerging from this study is that an AI system intended to reduce interruptions may itself become a source of interruption. The findings highlight the importance of considering not only what assistance the AI provides but also when and how this assistance is presented. By incorporating personalized break suggestions and social connection reminders, MayDay also recognizes the importance of self-care and human interaction alongside workplace productivity.

Although the present study does not establish measurable improvements in productivity or well-being, it provides a foundation for developing workplace companion AI systems that balance system autonomy with user autonomy. Future work should focus on functional implementation and empirical evaluation with a larger and more diverse participant sample.

\clearpage
\balance

\bibliographystyle{ACM-Reference-Format}
\bibliography{Bibliography}

\clearpage
\nobalance

\clearpage
\onecolumn
\appendix

\begin{center}
    {\Large\bfseries Appendix\par}
\end{center}
\medskip

\section{Competitive Analysis}
\label{app:competitive_analysis}

The competitive analysis of MayDay was conducted during the original development of the project in 2024. The analysis considered leading AI-driven productivity tools, including Google Gemini, Microsoft Copilot, and Zoom AI Companion. These tools were selected based on their integration into existing ecosystems, functionality, and user experience. Each competitor was analyzed for its approach to focus management, distraction reduction, and overall productivity enhancement.

The following descriptions reflect the observations made during the original design exploration rather than the current capabilities of these systems.

\subsection{Microsoft Copilot}
Microsoft Copilot is an AI-powered assistant integrated into Microsoft Office products. The original analysis primarily considered its capabilities in automation, document creation, and real-time collaboration.

\subsection{Zoom AI Companion}
Zoom Companion AI is focused on optimizing virtual meetings. The original analysis considered meeting assistance, scheduling, and automated summarization functionalities.

\subsection{Google Gemini}
Google Gemini AI is a versatile AI tool aimed at improving productivity across various domains. The original analysis considered its capabilities in task automation and integration with Google Workspace.

\subsection{Positioning of MayDay}
Rather than attempting to reproduce the complete functionality of these systems, MayDay explores a more specific interaction design centered on interruption prevention, interruption management, task resumption, and individual working preferences.

\begin{figure}[htbp]
    \centering
    \includegraphics[width=\linewidth]{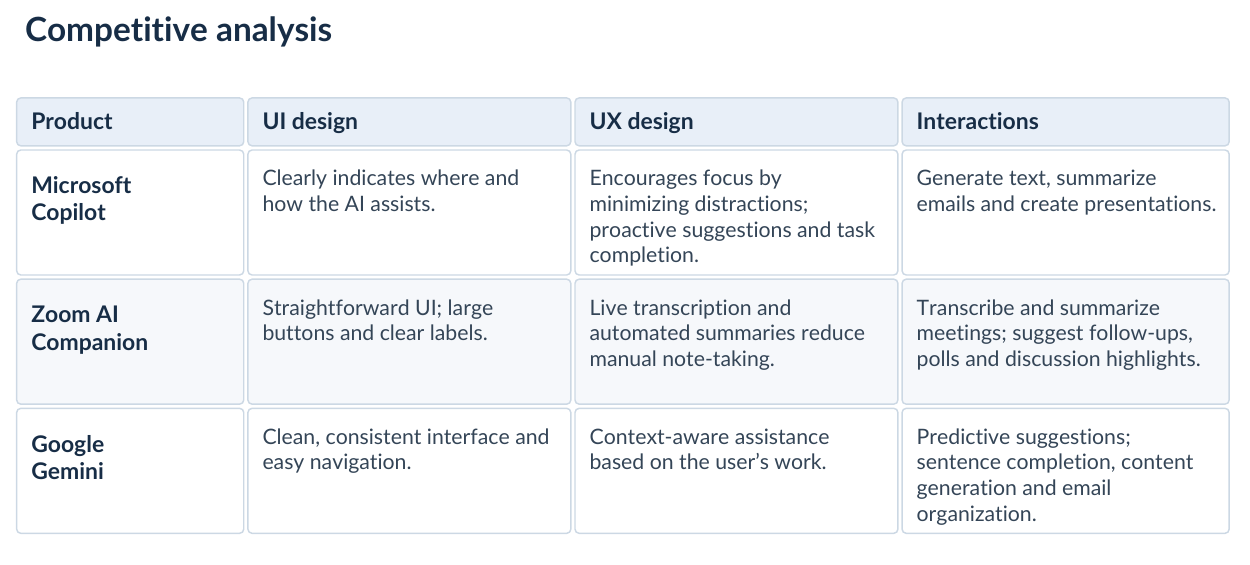}
    \caption{Comparative analysis of Microsoft Copilot, Zoom AI Companion, and Google Gemini in terms of user interface design, user experience, and interaction mechanisms, conducted in 2024.}
    \label{fig:competitive}
\end{figure}

The competitive analysis was used as an exploratory design activity rather than a systematic evaluation of competing systems. No comparative performance measurements were conducted.

\section{Detailed Research Methodology}
\label{app:detailed_methodology}

To structure our design process for effective problem-solving, we utilized the Double Diamond design approach developed by the Design Council \citep{DesignCouncil_DoubleDiamond}. This framework allowed us to explore and understand user needs and refine potential solutions through an iterative design process.

\noindent\textbf{Discover.} In this phase, we conducted user research through interviews to uncover user pain points and expectations. This foundational understanding guided our design direction and illuminated the challenges users face in maintaining focus and productivity. The literature review and competitive analysis complemented this phase by providing insights into existing approaches to interruption management and workplace assistance.

\noindent\textbf{Define.} Based on the insights gathered during the discovery phase, we refined our understanding of the core problems. We established clear focus areas to address specific user needs, ensuring that the design solutions would directly respond to the identified challenges. Affinity mapping was employed to organize the findings from the interviews and identify recurring concerns, preferences, and expectations.

\noindent\textbf{Develop.} This phase involved brainstorming and prototyping potential solutions. Collaborative workshops allowed us to generate ideas, and we created initial prototypes to explore different features. User feedback was integral in refining these prototypes, ensuring they aligned with user preferences and expectations. The development process included the creation and iteration of context scenarios, user personas, storyboards, and interactive wireframes.

\noindent\textbf{Deliver.} In the final phase, we focused on evaluating the refined design through a preliminary enactment session. The evaluation explored how a participant interacted with the proposed features in a simulated workplace scenario, with particular attention to interruption management, task resumption, and the timing of AI-generated recommendations. The feedback obtained from this session informed considerations for further design iterations.

The four phases were treated as interconnected activities, allowing findings from the user research and scenario analysis to inform subsequent design decisions.

\section{Supplementary User Research Materials}
\label{app:user_research_materials}

\subsection{Affinity Mapping}
\begin{figure}[htbp]
    \centering
    \includegraphics[width=\linewidth]{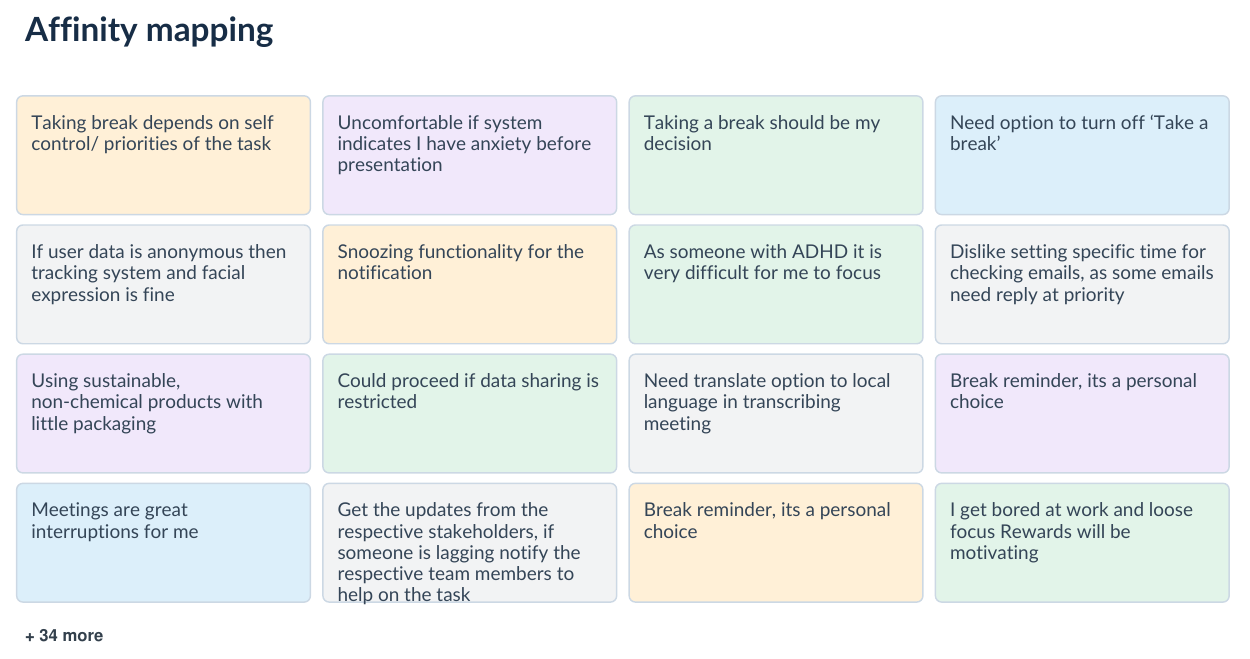}
    \caption{Selected affinity mapping notes capturing user preferences, pain points, and expectations identified during the formative user study.}
    \label{fig:user-research}
\end{figure}

In the evaluation phase, for analyzing the gathered insights, we employed affinity mapping to synthesize key points into distinct categories such as pain points, goals, and expectations. Figure~\ref{fig:user-research} presents the original affinity mapping materials.

\subsection{User Persona}
\label{sec:user_persona}
When it comes to enhancing productivity, understanding user personas is crucial for developing tailored solutions.

Three different user personas emerged from the conducted user study. The final persona represents a 30-year-old financial analyst with Attention Deficit Disorder (ADD) and Polycystic Ovary Syndrome (PCOS), seeking to improve focus and manage stress effectively.

The persona is presented as a design construct rather than clinical evidence or a description of a verified individual participant.

Key characteristics of this user include a strong preference for autonomy over notifications and reminders, a need for tools that manage time and prioritize tasks, and a desire for recognition of achievements to boost motivation. The user is open to utilizing technology but requires an interface that adapts to personal working styles. Understanding this persona is vital for creating a supportive AI solution that facilitates a productive work environment.

\begin{figure}[htbp]
    \centering
    \includegraphics[width=\linewidth]{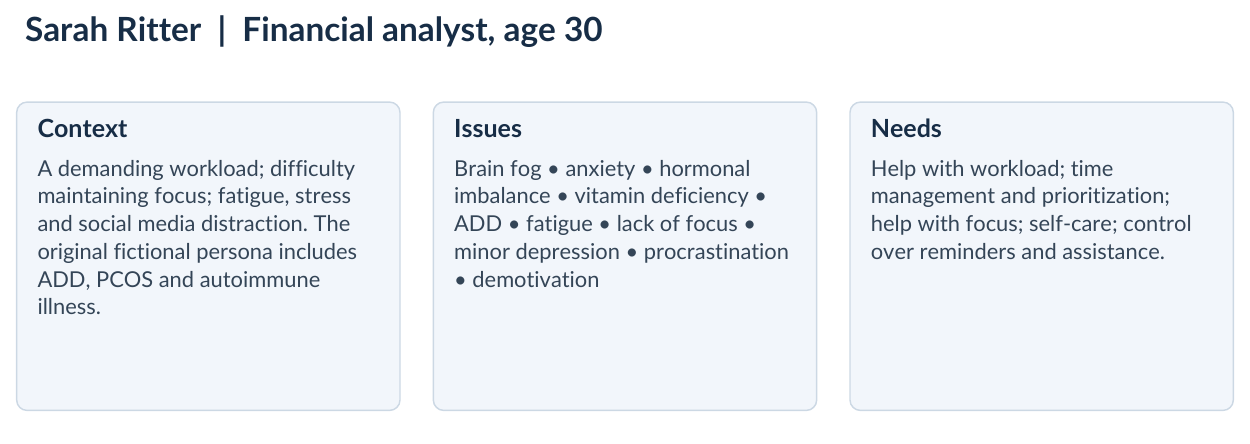}
    \caption{User persona representing individual challenges, working preferences, and support needs considered in the design of MayDay.}
    \label{fig:persona}
\end{figure}

\section{Scenarios}
\label{app:scenarios}

The following scenarios illustrate hypothetical interactions with MayDay and potential challenges associated with its proposed functionalities. Two of the four design scenarios are presented. Health-related recommendations and emotion inference mechanisms reflect the initial design exploration and are subject to the considerations discussed in Section~\ref{sec:ethical_considerations}.

In the early stages of user research, we created 3 different context scenarios, two are outlined in the following, to understand our users and how MayDay AI features can provide practical solutions for their issues. Each scenario display the perspective of one type of user and any existing issues or gaps they face at work environment, plus potential errors that might happen when using an intelligent system. Based on the gathered feedback from our supervisors, we have revised every scenario and defined one more to ensure they are aligned with our project goal and users' needs.

Based on the conducted literature review, the following 3 criteria are the primary focus of the AI to help users maintain focus and productivity, that are considered in drafting the scenarios:

See Figure~\ref{fig:focus} in the main manuscript.

\noindent \textbf{First Scenario:} User with ADHD. 
Taylor feels overwhelmed by the upcoming presentation and numerous appointments. Due to high levels of anxiety, he keeps switching tasks and struggles to stay focus on his tasks.

\noindent\textbf{Context: }Taylor arrives at work and starts the system. He has an important presentation with the whole team but before starting to work on that, he takes a look at today’s schedule. His presentation is at noon and there are several meetings in between, one is in 30 minutes.

\noindent\textbf{User Reaction:} The meeting is so close, I need to prepare a summary of my process with the project in hand for the meeting and my mind is with the presentation that I do not feel ready to present yet! (he keeps switching tasks and struggle to make progress)

\noindent\textbf{AI Reaction:} I noticed you switching tasks, should I set a timer for 25 minutes for deep work (with background 40 Hz wave music to relax the nervous system and enhance brain activity and focus with mute option) with a 5-minute break before your meeting? - there is a potential error that the system is wrong in its analysis.

\noindent\textbf{AI Reaction:} I suggest starting with meeting preparation in this phase.

\noindent\textbf{Action:} Taylor finds that helpful and press activate.

\noindent\textbf{Action:} Taylor notice that background music frequency is on mute by default! He tries unmute but at the moment he is too stressed to enjoy and relax with the music. He ends up muting it again.

\noindent\textbf{Action:} After 10 minutes into deep work, a colleague comes to his desk and interrupt his work. He stops and learns that he needs some important documents before the meeting, he feels frustration start running through his whole body…and after handing over the required file to his colleague, he changes his status on the system from ‘Available’ to ‘Do not disturb’!

\noindent\textbf{Response:} Taylor managed to finish the report. It took him longer than 10 minutes because of the interruption plus his struggle to maintain focus but he made it in 25 minutes!

\noindent\textbf{Response:} He check-marked the report from his To do list. 

\noindent\textbf{Potential Errors:}
Timing and context sensitivity: The AI might not adequately consider the urgency of the upcoming meeting and Taylor's need to prepare quickly. The suggested 25-minute work session might consume too much of Taylor's limited time, leaving insufficient time for effective meeting preparation.

\noindent\textbf{Solution:} Timer should be manually editable by the user.

\noindent\textbf{Action:} Taylor finds that the focus time is too long and click on the timer icon to change it manually.
Ineffective suggestion: The AI's suggestion of a 25-minute deep work session with background music might not align with Taylor's current mental state or needs.

\noindent\textbf{Solution:} “Set a Timer” suggestion should offer two key buttons, ‘Activate’ and ‘Cancel’. Background music should be on mute by default to give full authority to the user to decide.

\noindent\textbf{Action:} Taylor finds the suggestion unhelpful or stressful, that increase his anxiety and reduce his productivity further. So he decides to press cancel. disable sharing screen with AI as well as disabling further notifications from AI.

\noindent\textbf{User overload:} Under current pressure Taylor feel overwhelmed by AI tracking his work and notifications which is adding to his stress level. 

\noindent\textbf{Solution:} AI access and limitations can be decided on the Setting page.

\noindent\textbf{Action:} Taylor disable sharing screen from settings as well as disabling further notifications from the AI.

\noindent\textbf{Result:} This could lead to Taylor ignoring or completely disabling the AI, reducing its effectiveness in the long term.
Feedback and adoptation: The AI might not provide meaningful feedback or adapt quickly enough to Taylor's real-time responses and changes in needs. For example: the AI is set to suggest the following 

\noindent\textbf{well-being methods:} 1. Standing up every one hour, 2. Rest eyes after every 25 minutes to avoid eye strain, 3. Take a break in the coffee room with other available colleagues, 4. Take a walk for 5 minutes, 5. Start a mindful session to reduce cortisol (stress) level. 

\noindent\textbf{Action:} Taylor is in critical situations, between meetings, presentation, and report writing. He is not in a good state to take care of his health and socialize with people at the moment! So he gets frustrated by AI suggestions and end up putting the AI itself on ‘Do not disturb’!

\noindent\textbf{Result:} This could lead to Taylor ignoring or completely disabling the AI, reducing its effectiveness in the long term.

\noindent\textbf{Revisions:}

\noindent\textbf{Deep Work:} ‘Do not disturb’ should be implemented by default.

\noindent\textbf{Time Suggestion in Hectic situations:} The meeting is so close, there are lots of workload, the AI should suggest a shorter time period that fits the user's cognitive load based on the critical situation and time pressure. Example: Reduce Focus time from 25 to 10 or 15 minutes.

\noindent\textbf{Background Music:} Let the user decide if he wants the music or not in the first place. And if the user gets frustrated with background noise, the AI tracks his eye pupils and expressions to suggest turning it off. (Let the intelligent system track facial expression, eye tracking and automatically turn off or mute the music without distracting the user with notifications)

\noindent\textbf{Deep work / Busy status:} Let information come in, AI gives notification of the tasks that have higher priority but not the ones with lower priority. 

\noindent\textbf{Mindful practice:} Keep this for other contexts that have less urgency. 

\noindent\textbf{Resumption:} The most important thing is resumption, because when interruption happens people tend to forget what they were doing or where they were. 

\begin{figure}[htbp]
 \centering
 \includegraphics[width=\linewidth]{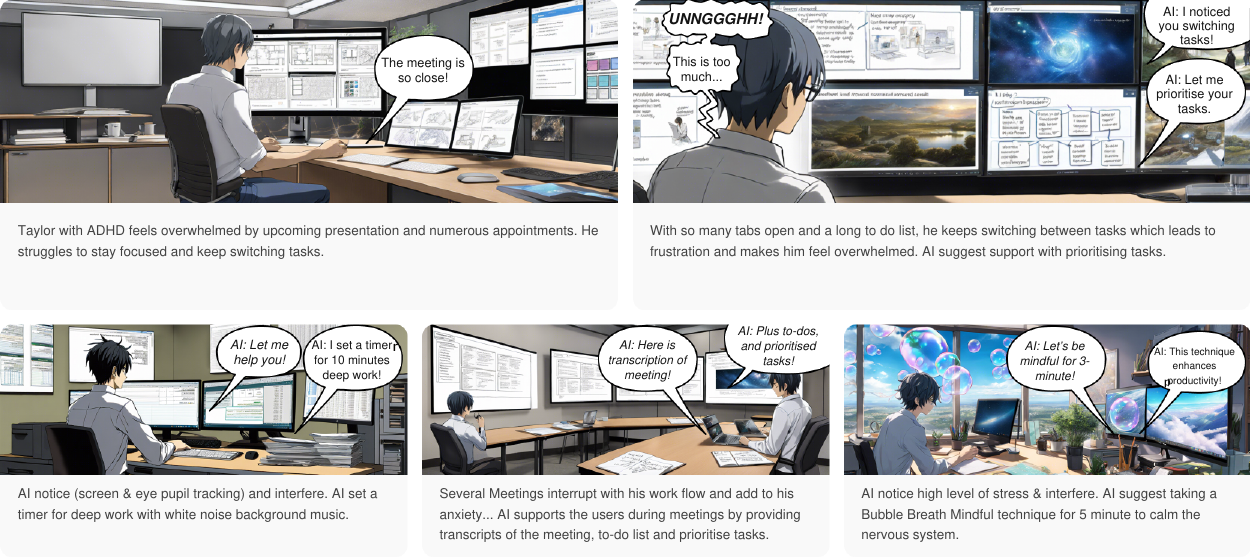}
 \caption{Scenario-based storyboard illustrating potential MayDay interactions during task switching, deep work, workplace meetings, and well-being activities.}
 \label{fig:story-board}
\end{figure}

\begin{figure}[htbp]
    \centering
    \includegraphics[width=\linewidth]{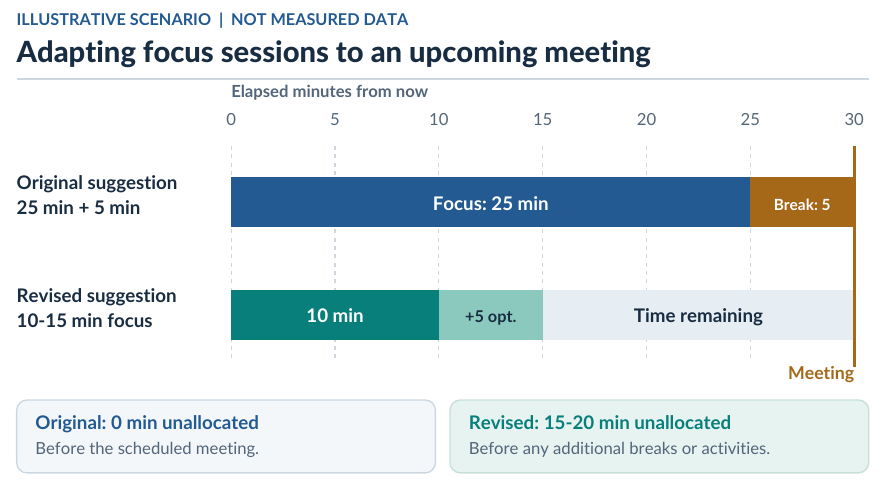}
    \caption{Illustrative comparison of the original and revised 
    focus session recommendations in the Taylor scenario, 
    considering the time available before an upcoming meeting.}
    \label{fig:scenario_timing}
\end{figure}

Figure~\ref{fig:scenario_timing} illustrates the difference 
between the original focus session suggestion and the revised 
context-aware recommendation considered during scenario 
development.

\subsection{Iteration of Scenarios}

Later on, in the phase of user research, we defined one more scenario in more detail, outlined in the following, to address three main focus of the project (preventing interruption, managing interruption, and resumption) more precisely. 

When it comes to productivity enhancement tools, understanding user needs is essential for developing effective focus management solutions. Initial scenarios highlighted users' discomfort with unsolicited break reminders, which often led to increased anxiety. Iterations focused on creating a more intelligent system that act to support based on context and personal needs of the user.

Additionally, scenarios addressing anxiety management before important presentations were refined to provide calming techniques, such as mindfulness exercises, instead of direct anxiety alerts, and it will be suggested to the user when there are no upcoming urgent deadline. Finally, for users facing challenges with ADHD or ADD, the focus was on creating personalized focus modes that filter distractions, allowing users to tailor their working environment for optimal productivity. These iterations ensure that the tool adapts to individual preferences and enhances user satisfaction.

\noindent\textbf{Fourth Scenario:} User with PCOS. 
Sarah is a 30-year-old woman working as a financial analyst. She has Polycystic Ovary Syndrome (PCOS), which causes hormonal imbalances, difficulties staying focused, and high levels of cortisol (stress hormone). She is suffering from lack of focus, brain fog, high level of stress, addiction to social media, and fearing that her productivity issues might lead to job loss. Additionally, she was diagnosed with autoimmunity two years before, having digestive system issues that caused vitamin deficiency and fatigue. All these physical conditions affected her mental health too and led to a minor depression. 

\noindent\textbf{Context:} Sarah has an important deadline by tomorrow, but she has been procrastinating the whole week and made little progress with the project in hand. She feels very frustrated by this work, feeling over guilty for making little progress, wasting time, and struggling with the urge of checking her social media. She has been neglecting her health, doing no exercise, not socializing, avoiding all messages from friends and family, and  just sitting for over 10 hours daily for the past week to finish this work but she is still far from getting half way through… She keeps blaming herself for being lazy and not being able to work. She finds the task complex, it needs her full concentration which is extremely challenging for her at the moment… She set 20 minutes timer in the morning but she is unable to remain focus and makes no progress. Every time the alarm goes off she sets another one and continues checking her Instagram… The more she gets closer to the deadline the more she feels anxious… Now a headache is added to the foggy brain and every 10 to 20 minutes she automatically reaches out to her phone to check Instagram and spends hours on that every time… It seems very difficult for her to resist this strong urge…

\noindent\textbf{User Reaction:} I should read these two lengthy reports (40 pages each full of statics), take key points, summarize them, and use them to write the final report (Keep switching between tabs)! We also started using a new approach for managing our finances that I am not familiar with! I need to read some articles to be able to use the method in our next year's suggestion plan, this is loads of work… Without thinking, reach out to grab her phone, automatically opens Instagram, and starts scrolling on her news feed.

\noindent\textbf{AI Reaction:} Hey Sarah, you have been scrolling for over 30 minutes now! How about taking a short break to stand up and get some fresh air?

\noindent\textbf{AI Reaction:} I suggest standing up for one minute and maybe taking a walk for 10 minutes to freshen up your mind. 

\noindent\textbf{User Reaction:} Thanks for reminding me of that! Although it is a good suggestion, I have to finish my to-do list for today, and cannot afford wasting time… So I prefer to get back to work!

\noindent\textbf{AI Reaction:} I understand that you prefer to work continuously, but based on your screen time, and your physical expressions today, it appears to me that you are under pressure! This can  cause lack of focus and high levels of anxiety which can decrease productivity…

\noindent\textbf{User Reaction:} I AM under pressure, I have lack of focus and I feel I am too lazy towards my responsibilities, and my job… 

\noindent\textbf{AI Reaction:} It is natural to feel that way… But know that you are not alone… There are a variety of factors that can affect your brain function like chronic diseases, life conditions, workload, stress level, lack of activity, depression, and your diet… Even only one of these factors is enough to cause severe fatigue, and less concentration.

\noindent\textbf{User Reaction:} Actually, I was diagnosed with autoimmunity and PCOS syndrome… And I am very stressed right now…

\noindent\textbf{AI Reaction:} That explains a lot! I am here to help you create a support system to manage the workload, prioritize, make a routine and above all take care of your health! My first suggestion is to reduce your sugar intake which can affect your brain function and reduce concentration. 

\noindent\textbf{AI Reaction:} Based on research findings, any activities that raise heartbeat is good for people with PCOS syndrome. This will regulate your mood and increase concentration. Exercise releases endorphin hormone, “feel good” chemical, that releases positive emotions and reduces cortisol “stress” / “anxiety” hormone levels. 

\noindent\textbf{AI Reaction:} I suggest taking a short break, for example going up the stairs for two to three story levels or walking up for only 5 minutes, preferably at a fast pace. 

\noindent\textbf{AI Reaction:} Meanwhile I divide the workload, make small tasks for when you are back. Here is the first task: Start reading the first 5 pages of the first report. 

\noindent\textbf{AI Reaction:} I will assist you with summarizing and taking key points of the text.

\noindent\textbf{User Reaction:} OK! I am convinced! Let me try that! I will climb the stairs.

\noindent\textbf{AI Reaction:} I set the exercise for climbing the stairs! Press end once you are finished. 

\noindent\textbf{Action:} Sarah checks her smartwatch and sees the 3-second countdown screen before the stopwatch begins. She stands up and walks up to the staircase. 

\noindent\textbf{Context:} After 5 minutes Sarah is back at her desk, she feels a positive change in her mood. Now that screen is active, she gets notification from AI where she left.

\noindent\textbf{AI Reaction:} Well done, you did a 5 minute exercise! Keep doing 4 more times of a 5 minute exercise to reach your exercise goal for today!

\noindent\textbf{AI Reaction:} Here is the first task to begin with, start reading the first 5 pages of the first report. I set the timer for 10 minutes.

\noindent\textbf{Action:} Sarah begins with reading. She forgot to end the exercise. After a few minutes her watch vibrates with a notification including three action buttons:

\noindent\textbf{AI Reaction:} End workout / Pause / Continue? 

\noindent\textbf{Action:} Sarah first checks all the info, feels happy about the results and then presses End workout.

\noindent\textbf{AI Reaction:} A new screen pops up displaying three main factors, Move, Exercise, Stand. Screen also displays the duration of the exercise, heart rate, blood oxygen, blood pressure, stress level, total calorie, active calorie. 

\noindent\textbf{Action:} Sarah checks her all the information, feeling positive to see the records, close the screen and continue with her work.

\noindent\textbf{AI Reaction:} Hey Sarah, you are reading lengthy reports. Do you want me to open Immersive Reader to help you with that? 

\noindent\textbf{User Reaction:} How can that help me? 

\noindent\textbf{AI Reaction:} Immersive Reader is a tool to assist you with reading and comprehension. This method helps you improve your focus on the text by changing font size and style, text and line spacing and background color. Immersive Reader also reads text aloud to you so that you can follow the audio along with the visual display. These can all help you remain focused, make documents easier to read, and save more time.

\noindent\textbf{AI Reaction:} New pop up displays Immersive Reader — Activate / Cancel?

\noindent\textbf{Action:} Sarah presses activate. She also needs a summary of the report with all key points so she press the “summary” button as well as the “key points” button.  

\noindent\textbf{Response:} Sarah finds the tool very useful and finally manages to remain focused for a longer span of time and finish the first report in an unexpectedly shorter time! She double checked the summary provided by AI, revised a few parts and added some notes. She looks at it, although it is a small progress but she is feeling satisfied, and a bit motivated to continue. She takes the same steps with the other report and finishes that one too. 

\noindent\textbf{User Reaction:} After working two hours straight, Sarah feels tired and likes to check her Instagram as a break. She picks up the phone and starts scrolling. 

\noindent\textbf{AI Reaction:} You have been working for two hours non stop! It’s time to stand up to release the pressure on your spine, take a 5 minute break, and take a few steps. 

\noindent\textbf{User Reaction:} Sarah ignores AI and continues scrolling… 
AI Reaction: Hey Sarah, I understand that scrolling on Instagram is fun and does not add to your cognitive load but it is negatively affecting your body posture and increasing eye strain… I suggest taking a 1 minute or just 20 seconds break from your screen and have your gaze outside a window up to 20 meters away to rest your eyes. 

\noindent\textbf{User Reaction:} This time Sarah is concerned about her health, feels pain and dryness on her eyes so she puts aside her phone and walks a few steps, opens the window and takes a deep breath. She comes back and starts working again but this is tiring and frustrating for her so after 10 minutes again she picks up the phone…

\noindent\textbf{AI Reaction:} Hey Sarah, you have been using Instagram on your phone for 15 minutes. And today you picked up your phone 12 times in the past 4 hours. This habit will disturb your concentration and workflow. I can help you create a mindful behavior towards using your phone and most used apps. Do you want me to set a 1 hour limit on Instagram to manage your usage per day? 

\noindent\textbf{User Reaction:} Sounds good, let’s do that!

\noindent\textbf{AI Reaction:} 1 hour limit is set for Instagram app! You can reduce or increase the time from setting “screen time” anytime you like. 

\noindent\textbf{AI Reaction:} Would you like to separate your 1 hour time limit into 3 multiple times of 20 minutes, one in morning, one in the afternoon and one at night?

\noindent\textbf{User Reaction:} Yes, do that!

\noindent\textbf{AI Reaction:} Your 1 hour Instagram app usage is now divided into 3 times per day. You can customize your plan later.

\noindent\textbf{Response:} This time when Sarah picked up her phone and immediately opened Instagram she got a message that she has 5 minutes left and screen will be down. She decides to close the app before the 5 minute is over. She gets back to work and continues without picking up her phone for the next 1 hour which is a great progress in her case. 

\noindent\textbf{Response:} This time based on the user's physical and mental health situation plus the urgency of the task, AI only notified the user to stand and rest her eyes after every one hour. User ignored a few notifications but took a 5 minute break with the rest of the notifications. Walking for at least 30 minutes or more  is suggested to people with chronic diseases and PCOS but this type of long breaks might trigger the user so it was avoided. 

\noindent\textbf{Response:} With the help of AI in summarizing, taking key points, immersive reading, and writing a draft of a new report based on collected information, Sarah managed to finish the task two hours after the end of working hours. 

\noindent\textbf{Potential Errors:}

\noindent\textbf{Timing and context sensitivity:} The AI might suggest breaks or exercises at times when Sarah feels too pressured to take them, leading to frustration and potentially worsening her stress.

\noindent\textbf{Solution:} The AI should be more context-aware, prioritizing critical deadlines over health reminders during high-pressure moments. It should offer customizable options for timing breaks and exercises, allowing Sarah to adjust according to her workload.

\noindent\textbf{Ineffective suggestion:} The AI might suggest breaks or exercises at times when Sarah feels too pressured to take them, leading to frustration and potentially worsening her stress.
Solution: The AI should be more context-aware, prioritizing critical deadlines over health reminders during high-pressure moments. It should offer customizable options for timing breaks and exercises, allowing Sarah to adjust according to her workload.

\noindent\textbf{User overload:} The AI provides too many suggestions at once (e.g., exercises, reading tools, screen time management), which could overwhelm Sarah, especially when she's already stressed.

\noindent\textbf{Solution:} The AI should prioritize one suggestion at a time based on the most immediate need, reducing cognitive load. It could also ask Sarah if she would like more than one suggestion or just focus on one task.

\noindent\textbf{Insufficient Personalization:} The AI might not fully account for Sarah's unique health conditions (PCOS, autoimmune issues) when suggesting physical activities or work routines, potentially leading to suggestions that are too generic or not suited to her specific needs.

\noindent\textbf{Solution:} The AI should integrate detailed health data to provide personalized suggestions, such as low-impact exercises for when Sarah is fatigued or dietary tips that consider her vitamin deficiencies and hormonal imbalance.

\noindent\textbf{Ineffective Distraction Management:} The AI’s approach to managing Sarah’s social media addiction might be too rigid, causing Sarah to feel restricted or even rebellious, leading to a breakdown in cooperation.

\noindent\textbf{Solution:} The AI should offer more flexible and motivational strategies, like positive reinforcement (e.g., rewarding Sarah for sticking to her limits) and gradually reducing screen time instead of imposing strict limits abruptly.

\noindent\textbf{Unaddressed Mental Health Concerns:} The AI focuses on productivity and physical health but might overlook the underlying mental health issues, such as Sarah’s minor depression, leading to a lack of holistic support.

\noindent\textbf{Solution:} The AI should integrate mental health support, such as offering mood-tracking, mindfulness exercises specifically designed to combat depression, or gentle encouragement to seek professional help if needed.

\noindent\textbf{Potential Misalignment with Urgent Tasks:} The AI might misinterpret Sarah's procrastination as laziness rather than recognizing it as a symptom of her anxiety and hormonal imbalance, leading to ineffective or frustrating interventions.

\noindent\textbf{Solution:} The AI should be programmed to recognize signs of anxiety-driven procrastination and offer supportive interventions, such as breaking down tasks into even smaller steps or providing calming techniques before focusing on work.

\noindent\textbf{Limited Adaptation to User Feedback:} If Sarah ignores or cancels multiple AI suggestions, the AI might not adapt quickly enough, continuing to offer the same type of suggestions without adjusting its approach based on her responses.

\noindent\textbf{Solution:} The AI should have adaptive learning algorithms that adjust its strategies in real-time based on Sarah's feedback, gradually refining its approach to better suit her needs and preferences.

\noindent\textbf{Potential to Increase Anxiety:} Constant notifications and reminders from the AI could inadvertently increase Sarah's anxiety, especially if she feels she’s not meeting expectations.

\noindent\textbf{Solution:} The AI should monitor the user's stress levels and adjust the frequency of notifications accordingly, offering more supportive and less frequent prompts when high stress is detected.

\noindent\textbf{Incomplete Follow-Up on Task Progress:} The AI might not follow up effectively on tasks that Sarah starts but does not complete, leading to unfinished work or lack of closure.

\noindent\textbf{Solution:} The AI should track incomplete tasks and gently remind Sarah to revisit them at appropriate times, offering help to break down or simplify tasks further if needed.

The scenarios were used during the formative user study to understand users' expectations, pain points, and concerns regarding the proposed interaction mechanisms.

\subsection{Summary of Potential Interaction Errors}

Table~\ref{tab:scenario_errors} summarizes selected potential errors identified during scenario development and the corresponding proposed design responses. These are design considerations, not observed error rates.

\begin{table}[htbp]
    \centering
    \caption{Selected potential interaction errors identified during scenario development and corresponding proposed design responses.}
    \label{tab:scenario_errors}
    \small
    \begin{tabular}{@{}p{0.25\linewidth}p{0.32\linewidth}p{0.34\linewidth}@{}}
        \toprule
        \textbf{Potential Error} & \textbf{Interaction Challenge} & \textbf{Proposed Design Response} \\
        \midrule
        Inappropriate intervention timing & The AI recommends a focus session or break that conflicts with an upcoming commitment. & Consider upcoming commitments and provide manually editable intervention settings. \\
        \addlinespace
        Ineffective recommendations & Suggested activities or background music do not align with the user's current preferences. & Provide explicit accept and dismiss options, with optional features disabled by default where appropriate. \\
        \addlinespace
        User overload & Multiple simultaneous recommendations introduce additional interaction demands. & Prioritize one relevant recommendation at a time and allow notifications to be postponed. \\
        \addlinespace
        Insufficient personalization & Predefined focus sessions and reminders do not accommodate individual working preferences. & Provide customizable timers, notification settings, and focus management mechanisms. \\
        \addlinespace
        Incomplete task resumption & The user experiences difficulties recalling previous activities following an interruption. & Provide contextual reminders, task summaries, and information concerning incomplete tasks. \\
        \addlinespace
        Repeated unwanted interventions & The AI continues to provide recommendations that the user has repeatedly dismissed. & Allow users to modify intervention preferences or temporarily disable AI-generated recommendations. \\
        \addlinespace
        Privacy concerns & Continuous monitoring or recording may exceed the user's expectations regarding data collection. & Provide transparent data collection settings and explicit controls over monitoring features. \\
        \bottomrule
    \end{tabular}
\end{table}

\section{Supplementary Interface and Visual Design}
\label{app:visual_design}

The design process for MayDay was iterative, starting with wireframes based on the defined scenarios, user research findings and competitive analysis. Prior to designing the wireframes, we defined a visual design style guide including typography, icons, and interactive components based on the crafted mood board.

\subsection{Overview of Proposed Functionalities}

\begin{figure}[htbp]
    \centering
    \includegraphics[width=\linewidth]{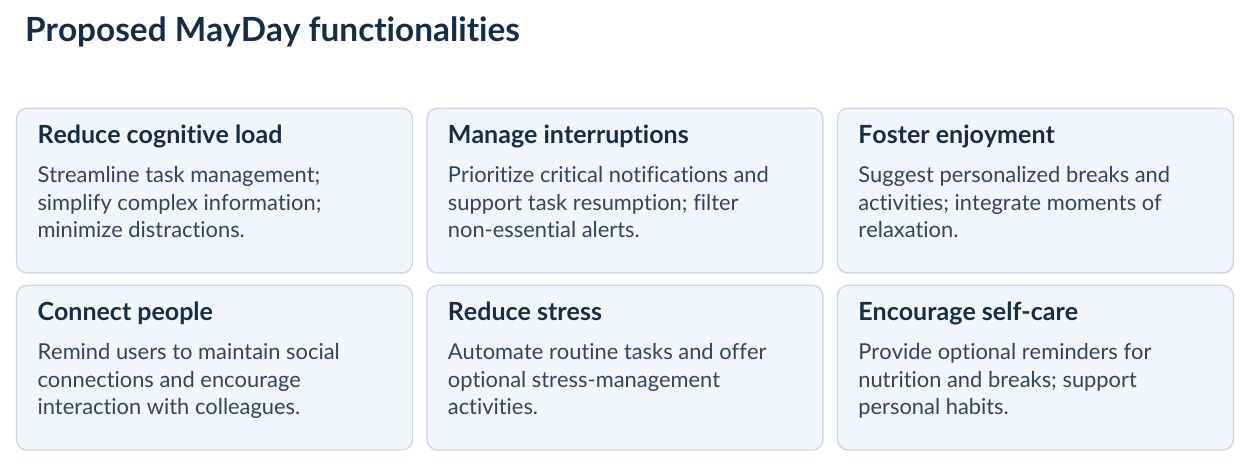}
    \caption{Core design objectives and proposed functionalities of MayDay for supporting productivity, interruption management, social interaction, and individual well-being.}
    \label{fig:solutions}
\end{figure}

\subsection{Design Requirement Traceability}
\label{app:requirement_traceability}

\begin{figure}[htbp]
    \centering
    \includegraphics[width=\linewidth]{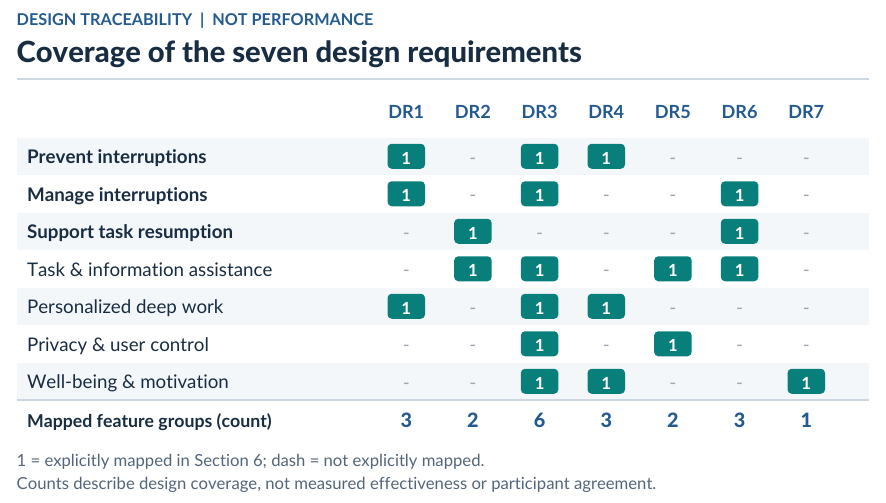}
    \caption{Traceability matrix linking the proposed functional 
    groups of MayDay to design requirements DR1--DR7, including 
    their respective coverage counts.}
    \label{fig:requirement_traceability}
\end{figure}

Figure~\ref{fig:requirement_traceability} illustrates the 
relationship between the proposed MayDay functionalities and 
the seven design requirements identified in 
Section~\ref{sec:design_requirements}. The coverage counts 
represent the number of functional groups explicitly 
associated with each requirement.

\subsection{Interactive Wireframes}

The design of MayDay is complemented by interactive wireframes that serve as a visual blueprint for the user interface (UI) and user experience (UX). These wireframes illustrate the layout, functionality, and interaction flow of the application.

\noindent\textbf{Home Screen.} Provides a dashboard overview of tasks, focus status, and upcoming reminders. Includes quick access buttons for starting a deep work session and checking notifications.

\noindent\textbf{Email Prompts.} Provides mechanisms for reviewing summarized information from work-related emails and considering potential follow-up actions.

\begin{figure}[htbp]
    \centering
    \includegraphics[width=\linewidth]{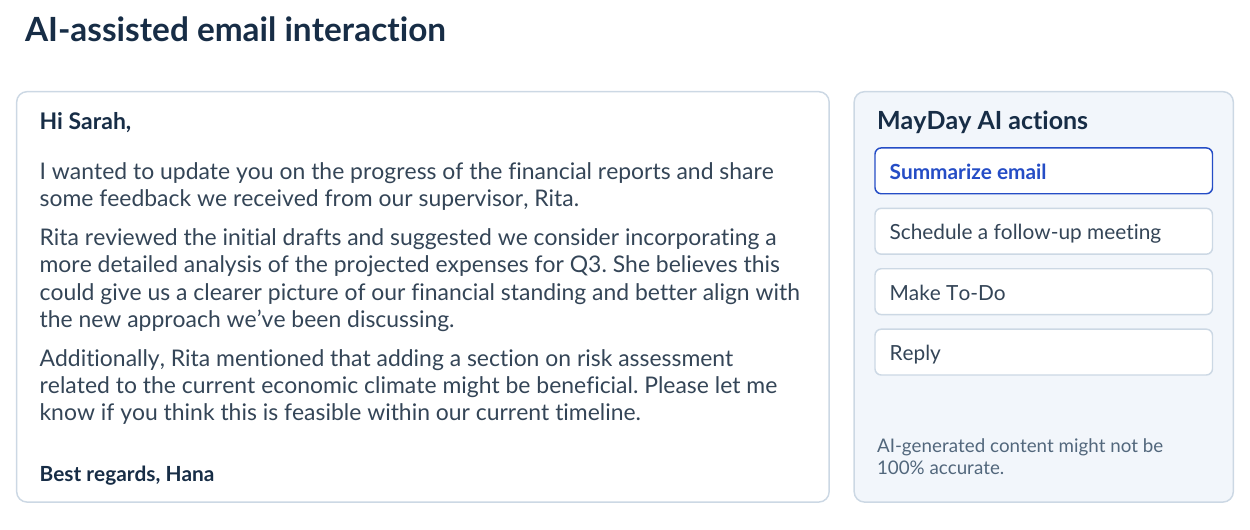}
    \caption{AI-assisted email interaction interface providing contextual options for summarization, task creation, meeting scheduling, and response generation.}
    \label{fig:prompts}
\end{figure}

\noindent\textbf{Task Management.} Displays a list of tasks based on their priority with options to prioritize, snooze, or mark as complete. Allows users to categorize tasks based on urgency or type.

\noindent\textbf{Focus Mode Activation.} Offers users the option to activate deep work mode, with settings to customize the duration and background music preferences. Includes a visual timer that shows the remaining focus session time.

\begin{figure}[htbp]
    \centering
    \includegraphics[width=\linewidth]{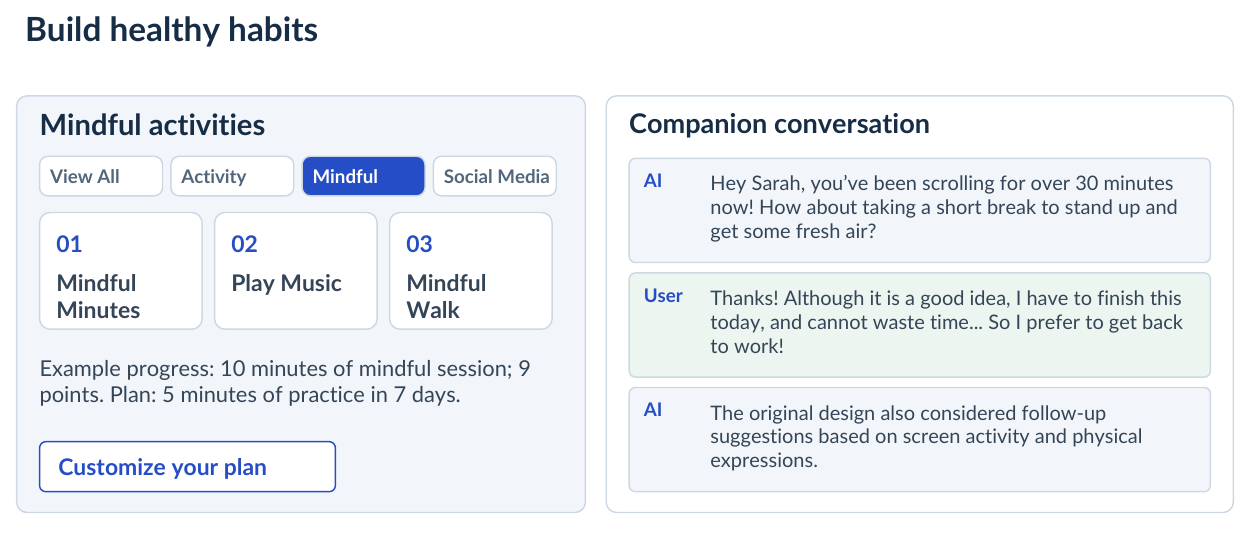}
    \caption{Personalized habit management interface integrating mindful activities, customizable goals, progress tracking, and conversational AI assistance.}
    \label{fig:Habits}
\end{figure}

\noindent\textbf{Progress Tracking.} Visualizes user achievements and progress through graphs and reward notifications. The proposed interface for supporting personal habits is illustrated in Figure~\ref{fig:Habits}.

\noindent\textbf{Settings Menu.} Provides options for customizing notifications, managing privacy settings, and adjusting personal preferences. Allows users to opt in or out of tracking features and manage data sharing preferences.

\FloatBarrier

\subsection{Mood Board}
\label{app:moodboard}

\begin{figure}[htbp]
    \centering
    \includegraphics[width=\linewidth]{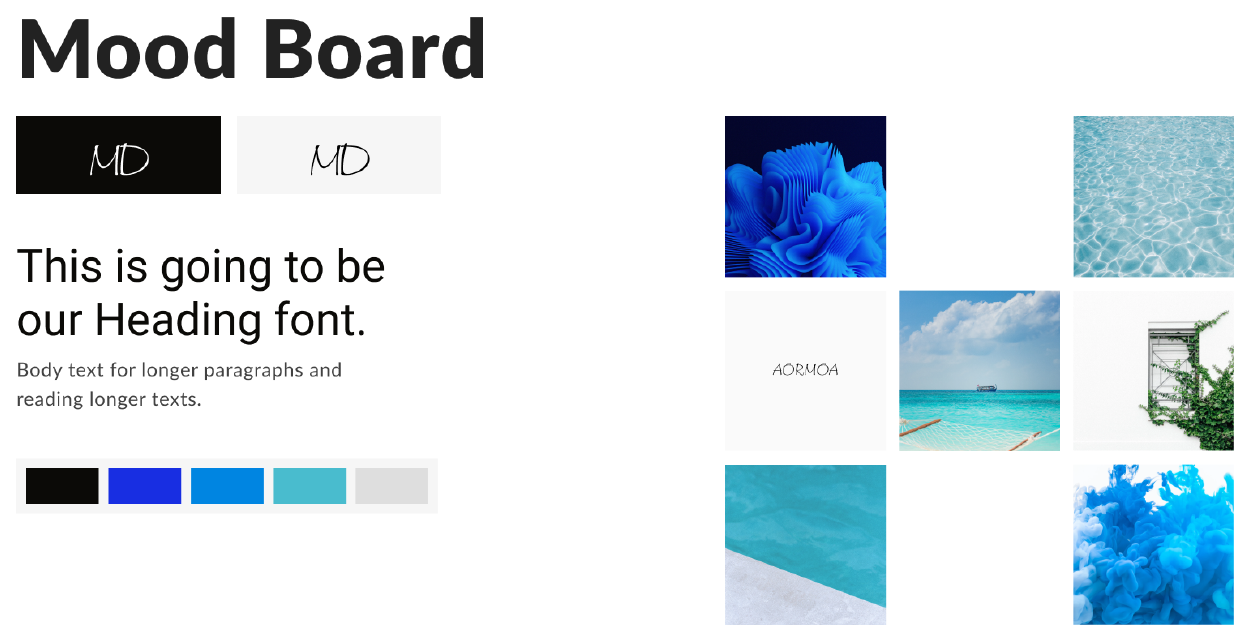}
    \caption{MayDay mood board defining the visual direction,
    colour palette, imagery, and aesthetic principles of the
    proposed interface.}
    \label{fig:mood-board}
\end{figure}

\FloatBarrier

\subsection{Typography}
\label{app:typography}

\begin{figure}[htbp]
    \centering
    \includegraphics[width=\linewidth]{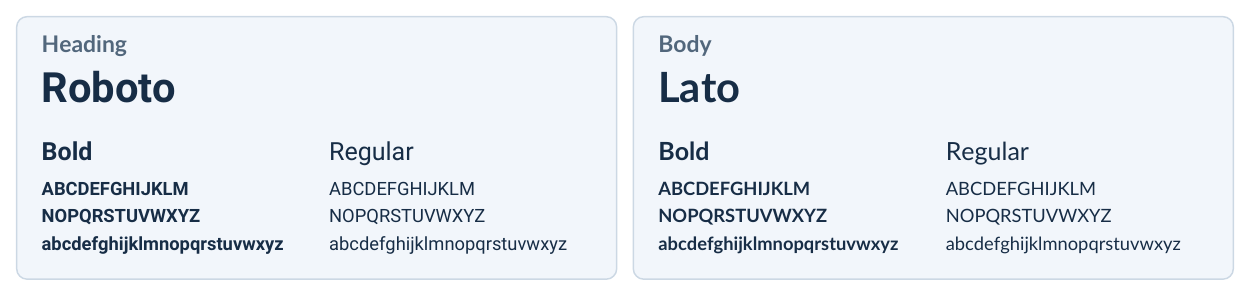}
    \caption{MayDay typography guidelines using Roboto for
    headings and Lato for body text to establish a consistent
    visual hierarchy.}
    \label{fig:Typography}
\end{figure}

\FloatBarrier

These visual design materials are provided as documentation of the original design process rather than empirically validated interface design guidelines. Any historical emotion inference features depicted in these materials are subject to the considerations in Section~\ref{sec:emotion_inference}.

\section{Future System Development and Evaluation}
\label{app:future_development}

\begin{figure}[htbp]
    \centering
    \includegraphics[width=\linewidth]{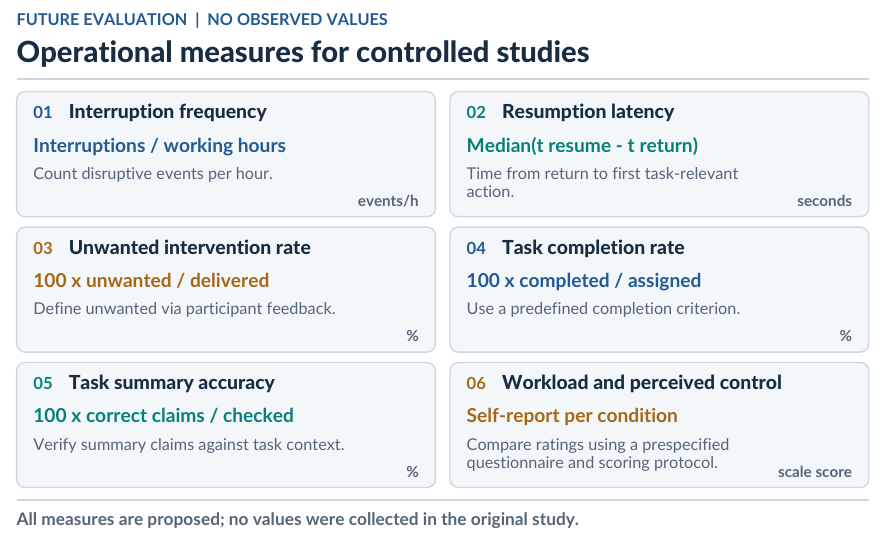}
    \caption{Proposed evaluation metrics for interruption 
    management, task resumption, task performance, summary 
    accuracy, cognitive workload, and perceived user control.}
    \label{fig:proposed_metrics}
\end{figure}

Figure~\ref{fig:proposed_metrics} presents operational 
definitions of selected quantitative measures that could 
be employed in future controlled evaluations of MayDay.

\subsection{Proposed System Components}

Future development should prioritize preventing interruptions, managing interruptions, and supporting task resumption. The following components represent proposed directions for future implementation rather than an implemented system architecture.

\noindent\textbf{Context Management.} Maintain relevant information regarding ongoing tasks, upcoming commitments, incomplete activities, and explicitly defined user preferences.

\noindent\textbf{Interruption Management.} Identify the relevance and urgency of incoming information and determine whether notifications should be presented, postponed, or consolidated.

\noindent\textbf{Task Resumption.} Generate contextual summaries and reminders that assist users in recovering relevant information following interruptions.

\noindent\textbf{Intervention Management.} Determine whether an AI-generated recommendation should be presented to the user, considering the potential usefulness of the assistance and the interaction demands it introduces.

\noindent\textbf{Personalization.} Incorporate explicit user preferences and feedback to refine notification settings, focus sessions, and other interaction mechanisms.

\noindent\textbf{User Control and Privacy.} Provide transparent controls over data collection, AI-generated recommendations, and actions performed on behalf of the user.

\subsection{Proposed Evaluation Framework}

A potential evaluation approach would involve comparing different conditions, including conventional notification management, AI-assisted interruption management, and AI-assisted interruption management combined with contextual task resumption.

Such comparisons would provide an opportunity to investigate the individual contributions of the proposed interaction mechanisms rather than evaluating all functionalities as a single intervention.

\begin{table}[htbp]
    \centering
    \caption{Proposed evaluation dimensions and corresponding measures for future investigation of MayDay. These measures were not collected in the present study.}
    \label{tab:future_evaluation}
    \small
    \begin{tabular}{@{}p{0.20\linewidth}p{0.35\linewidth}p{0.36\linewidth}@{}}
        \toprule
        \textbf{Evaluation Dimension} & \textbf{Potential Measures} & \textbf{Evaluation Objective} \\
        \midrule
        Interruption management & Interruption frequency, notification relevance, and inappropriate interruption rate. & Investigate whether the system reduces unnecessary interruptions while preserving access to important information. \\
        \addlinespace
        Task resumption & Resumption latency, task continuation accuracy, and task summary usefulness. & Determine whether contextual information supports the recovery of interrupted activities. \\
        \addlinespace
        Task performance & Task completion time, completion rate, and task-related errors. & Investigate whether the proposed assistance supports task completion without introducing additional errors. \\
        \addlinespace
        Cognitive workload & Self-reported workload, perceived interaction effort, and additional actions required to regulate AI behavior. & Examine whether the proposed assistance reduces or introduces additional cognitive demands. \\
        \addlinespace
        User autonomy & Perceived control, intervention dismissal frequency, preference modifications, and system override behavior. & Investigate whether users retain sufficient control over AI-generated interventions. \\
        \addlinespace
        Personalization & Recommendation acceptance, perceived relevance, and consistency with user-defined preferences. & Examine whether the proposed mechanisms accommodate individual working preferences. \\
        \addlinespace
        Well-being and user experience & Self-reported stress, satisfaction, perceived usefulness, and perceived intrusiveness. & Investigate the relationship between AI-assisted productivity and the user's subjective experience. \\
        \addlinespace
        Long-term interaction & Continued system use, changes in preferences, and repeated dismissal of recommendations. & Investigate whether the proposed assistance remains useful over extended periods. \\
        \addlinespace
        Technical reliability & Task summary accuracy, intervention decision errors, response latency, and unauthorized action attempts. & Evaluate the reliability and appropriateness of the underlying computational mechanisms. \\
        \bottomrule
    \end{tabular}
\end{table}

Future evaluations should also consider the possibility that different interaction mechanisms may introduce competing outcomes. Therefore, the effectiveness of the proposed system should not be assessed solely through a single measure of productivity or task performance.

A combination of quantitative measurements and qualitative feedback would provide a more comprehensive understanding of how the proposed interaction mechanisms influence users' activities and experiences.
\clearpage

\end{document}